\documentclass[11pt,letterpaper]{article}
\usepackage[T1]{fontenc}
\usepackage{lmodern}
\usepackage[letterpaper,margin=1in]{geometry}
\usepackage{amsmath,amssymb,amsthm,booktabs,microtype}
\usepackage{xcolor,tikz,hyperref}
\microtypesetup{expansion=false}
\usetikzlibrary{arrows.meta,positioning}
\definecolor{linkink}{HTML}{15556C}
\definecolor{touchink}{HTML}{156778}
\definecolor{lightink}{HTML}{DFE8EA}
\newif\ifanonymous
\ifdefined\AnonymousSubmission\anonymoustrue\else\anonymousfalse\fi
\ifanonymous
  \usepackage{etoolbox}
  \hypersetup{pdfauthor={}}
  \makeatletter
  \patchcmd{\PDF@FinishDoc}{/Author(\@pdfauthor)}{}{}{}
  \makeatother
\else
  \newcommand{\manuscriptauthor}{Moshe Lewenstein}
  \hypersetup{pdfauthor={\manuscriptauthor}}
\fi
\hypersetup{colorlinks=true,linkcolor=linkink,citecolor=linkink,urlcolor=linkink,
pdftitle={A 9/4 Lower Bound for Greedy Binary Search Trees}}
\newtheorem{theorem}{Theorem}[section]
\newtheorem{lemma}[theorem]{Lemma}
\newtheorem{proposition}[theorem]{Proposition}
\newtheorem{corollary}[theorem]{Corollary}
\theoremstyle{definition}

\theoremstyle{remark}
\newtheorem{costremark}{Remark}
\newcommand{\OPT}{\operatorname{OPT}}
\newcommand{\rev}{\operatorname{rev}}
\begin{document}
\hypersetup{pageanchor=false}
\begin{titlepage}
\thispagestyle{empty}
\vspace*{0.46in}
\begin{center}
{\LARGE\bfseries A \(9/4\) Lower Bound for Greedy Binary Search Trees\par}
\ifanonymous\else
\vspace{1.0em}
{\large\manuscriptauthor}\par
\vspace{2pt}Department of Computer Science, Bar-Ilan University
\fi
\end{center}
\vspace{1.25em}
\begin{abstract}
\normalsize
Greedy has competitive ratio at least \(9/4\) in the binary search tree model that counts the distinct keys touched on each search. Sadeh and Kaplan proved a lower bound of two. For every target below \(9/4\), we give arbitrarily long sequences on a fixed finite set of keys for which Greedy exceeds that ratio from every initial tree. More generally, a uniform bound \(G(X)\le a\,\OPT(X)+b|X|+f(n)\) requires \(4a+b\ge9\).

Our construction starts with a cyclic bitonic permutation on at least two keys. If it has \(k\) keys, its limiting offline cost per period is \(2k+\lfloor k/2\rfloor-2\), regardless of which intermediate keys occur on the ascent. For the period we use, an optimal tree restructures while keeping certain keys as leaves. Both this tree and Greedy touch these leaves only when they are requested. Replacing the leaves by smaller instances interleaves their searches. Each visit to a replaced leaf subtracts one touch from each outer cost, giving exact recurrences for Greedy and the unrestricted offline optimum at every depth.

The recursive period also admits an optimal Greedy execution. Fix either reading direction of the length-\(m\) period. A preparation of fewer than \(4m\) requests then makes Greedy optimal on every subsequent copy from every initial tree. Comparing the two executions shows that deleting a single block of requests or reversing the sequence can increase Greedy's cost by a factor arbitrarily close to \(9/4\) from every initial tree. Sadeh and Kaplan obtained a factor of two in both cases. In particular, approximate monotonicity under deletion requires a constant of at least \(9/4\). Harmon's simulation embedding shows that a uniform multiplicative bound for approximate monotonicity would imply dynamic optimality for Greedy.

A second construction gives a ratio strictly above two on 47 stored keys, only 21 of them requested. With at most seven distinct requested keys and arbitrary finite storage, an exhaustive certificate gives the sharp recurrent ratio \(19/10\).
\end{abstract}
\end{titlepage}
\hypersetup{pageanchor=true}

\section{Introduction}\label{sec:intro}
A binary search tree follows a path from the root to the requested key and can restructure itself by rotations. A balanced tree on \(n\) keys guarantees \(O(\log n)\) time per search, which is optimal in the worst case for a single request. Over a sequence of requests, keeping frequently requested keys near the root can reduce the total cost. The \emph{dynamic optimality} problem asks how closely an online tree, which sees one request at a time, can match an offline tree that knows the entire sequence and can restructure after each search. An online algorithm is \(c\)-competitive if its cost on every sequence is at most \(c\) times the offline optimum, up to an additive term depending only on \(n\). If \(c\) is a constant, the algorithm is dynamically optimal.

Sleator and Tarjan conjectured that their splay trees are dynamically optimal \cite{ST85}. The conjecture remains open, as does the existence of any constant-competitive online BST. Tango trees were the first \(O(\log\log n)\)-competitive online BSTs \cite{DHIP}. Multi-splay trees \cite{WDS} and chain-splay trees \cite{Geo} achieve the same ratio. All three analyses use Wilber's interleave lower bound on the optimum \cite{Wilber}.

Greedy is the other main candidate for dynamic optimality. Lucas \cite{Lucas} and Munro \cite{Munro} described the offline rule we call GreedyFuture. It uses future requests to decide how to rearrange the current search path. Demaine, Harmon, Iacono, Kane, and P\u{a}tra\c{s}cu gave an online geometric form of this rule \cite{DHIKP}. Represent a request for key \(x\) at time \(t\) by the point \((x,t)\), and add a point \((z,t)\) for each other key \(z\) touched during the search. A point set is \emph{arborally satisfied} if the rectangle spanned by any two points in different rows and columns contains a third point of the set. These are exactly the point sets of BST executions. When the initial tree can be chosen freely, the offline optimum is the smallest size of a satisfied set containing the requests.

Geometric Greedy adds the fewest points to each new row that keep the set satisfied. It selects the requested key and scans outward on both sides. The scan selects a key if it was touched more recently than the requested key and every intervening key. For keys still untouched, shallower depth in the initial tree counts as a more recent touch (Section~\ref{sec:model}). This rule uses only the past and the current request. Its touch sets are exactly the search paths of GreedyFuture, and an online BST can simulate it with constant-factor overhead \cite{DHIKP}. We count distinct keys touched per search, including the requested key. In these units geometric Greedy and GreedyFuture have the same cost from every initial tree (Appendix~\ref{app:equiv}).

Both Splay and Greedy adapt to regularities in the requests. Greedy has logarithmic amortized cost and satisfies the working-set and sequential-access bounds \cite{Fox} and the dynamic finger bound \cite{IL}. Its cost is near-linear on access permutations that avoid a fixed pattern \cite{CGKMS} and on sequences of deque operations \cite{CGJ}. Until recently, neither algorithm was known to be \(o(\log n)\)-competitive. Chmel, Haeupler, Hlad\'{\i}k, Kouck\'y, Roeyskoe, Rozho\v{n}, Sladk\'y, and Tarjan proved that Splay is \(O(\log\log n\,(\log\log\log n)^2)\)-competitive \cite{CHH}. For Greedy, Guo, Pettie, Skora, and Wan proved a competitive ratio of at most \(2^{O(\sqrt{\log\log n})}\) \cite{GPSW}. Lewenstein proved that geometric Greedy is \(O(\log\log n)\)-competitive with an additive \(O(n)\) term for an arbitrary initial tree \cite{ML}. Constant competitiveness remains open for both algorithms.

Levy gives a lower bound of two on the competitive ratio of Splay \cite[Section~2.5]{Levy}. For GreedyFuture, Sadeh and Kaplan raised the lower bound from \(4/3\) to two. At multiplicative coefficient one, they also proved an additive gap of \(\Omega(m\log\log n)\) from \(\OPT\) \cite[Theorems~4 and~5]{SK}. GreedyFuture keeps a fixed tree on their hard sequences. They asked whether sequences on which the tree changes could give a stronger lower bound \cite[Section~4]{SK}. We construct such sequences with ratios tending to \(9/4\). Sadeh and Kaplan also showed that deleting requests or reversing a sequence can nearly double the cost of GreedyFuture \cite[Theorems~6 and~7]{SK}. Our sequences raise both factors to \(9/4\).

\paragraph{The lower bound.}
Let \(G_T(X)\) be Greedy's cost from a prescribed BST \(T\) on \(n\) keys. The offline optimum \(\OPT(X)\) may choose the initial tree and restructure after every search. If the comparator must start at \(T\), we denote its optimum by \(\OPT_T(X)\). A \emph{returning} execution ends the period in its initial tree. We write \(W^s\) for \(s\) consecutive copies of \(W\).
\begin{theorem}\label{thm:main}
For integers \(r\ge2\) and \(d\ge0\), there are a BST \(T_{r,d}\) and a word \(W_{r,d}\) of length \(m_d=(2r)^d\) such that, for every integer \(s\ge1\),
\[
  G_{T_{r,d}}(W_{r,d}^{s})=s m_d g_d,\qquad
  \OPT(W_{r,d}^{s})=s m_d c_d.
\]
The optimum has a returning execution, and, with \(q=2^{-d}\),
\begin{equation}\label{eq:means}
  g_d=(9-6/r)(1-q)+q,\qquad
  c_d=(4-2/r)(1-q)+q.
\end{equation}
There is a prefix of fewer than \(6m_d\) requests, depending only on \(r,d\), after which every initial BST incurs exactly \(s m_d g_d\) Greedy touches on the next \(s\) periods.
\end{theorem}
The ratio tends to \(9/4\) as \(r,d\to\infty\). For fixed \(r,d\) we can repeat the same word arbitrarily often, so an additive allowance depending only on the universe size vanishes in the limiting ratio. The lower bound also holds against \(\OPT_T\). We can choose the sequences so that every stored key recurs.

\begin{costremark}[Cost conventions]\label{rem:cost}
The exact \(\OPT\) values in this paper use a root-connected touched set on each search. In Sadeh and Kaplan's Definition~1 \cite{SK}, a row costs \(|P_t\cup U_t|\), where \(P_t\) is the search path and \(U_t\) is the smallest subtree spanning the rotated edges. If these sets are disjoint, the connecting path can be omitted from their charge. Write \(\OPT^{\rm SK}_T\) for their optimum from \(T\). A rearrangement of a root-connected touched set can be implemented by rotations within its keys. Convert its old and new induced trees to the same right spine while preserving the ordered fringe, then reverse the second conversion. Its cost under their rule is therefore at most its cost here, so \(\OPT^{\rm SK}_T(X)\le\OPT_T(X)\). GreedyFuture rearranges only its search path, and Appendix~\ref{app:equiv} identifies that path with the geometric touch row. Its numerator is consequently the same in both conventions. The \(9/4\) lower bound transfers, while our exact optimum calculations refer to the root-connected convention.
\end{costremark}

\begin{corollary}\label{cor:trade}
If \(G_T(X)\le a\,\OPT(X)+b|X|+f(n)\) holds uniformly with constant coefficients and a finite \(f(n)\), then \(4a+b\ge9\). This also holds with \(\OPT_T\) in place of \(\OPT\). In particular, for every \(\varepsilon>0\), some fixed universe admits arbitrarily long words with
\[
                    G_T(X)\ \ge\ 2\,\OPT(X)+(1-\varepsilon)|X|.
\]
\end{corollary}

\paragraph{Deletion, reversal, and the initial tree.}
Write \(\rev(X)\) for \(X\) read backward. Deleting requests cannot increase the freely initialized optimum, and reversing the sequence preserves it. With a prescribed start \(T\), equation~\eqref{eq:start} gives \(\lvert\OPT_T(X)-\OPT_T(\rev(X))\rvert\le n\). An algorithm is \emph{approximately monotone} with constant \(c\) if, from every initial tree, its cost on a subsequence is at most \(c\) times its cost on the whole sequence \cite[Definition~8]{SK}. A competitive guarantee \(G_T(Z)\le c\,\OPT(Z)+f(n)\) implies \(G_T(X')\le c\,G_T(X)+f(n)\) for every subsequence \(X'\) of \(X\). The additive term carries over to this inequality. Harmon's simulation embedding shows that a uniform multiplicative bound on approximate monotonicity for GreedyFuture implies dynamic optimality \cite{Harmon,SK}. Levy and Tarjan established the analogous connection for Splay under the name \emph{subsequence property} \cite{LT}. Sadeh and Kaplan proved a lower bound of two both for the approximate-monotonicity constant of GreedyFuture and for the factor by which reversal can increase its cost \cite[Theorems~6 and~7, Corollary~9]{SK}. The periods in Theorem~\ref{thm:main} raise both lower bounds to \(9/4\).

\begin{theorem}\label{thm:delrev}
Let \(r\ge2\) and \(d\ge1\), and abbreviate \(W=W_{r,d}\), \(m=m_d\), and \(n=n_d\), the number of stored keys. Let \(P\) be the prefix of Theorem~\ref{thm:main}. There is a word \(R\) of fewer than \(3m\) requests, all to keys requested in \(W\), such that the following hold for every initial BST \(T\) and every \(s\ge1\).
\begin{enumerate}
\item \emph{Deletion.} Let \(X=PRW^{s+1}\), and let \(X'=PW^{s+1}\) be obtained from \(X\) by deleting the block \(R\). Then
\[
   G_T(X')\ \ge\ (s+1)\,m g_d,\qquad G_T(X)\ \le\ s\,m c_d+10mn .
\]
\item \emph{Reversal.} Let \(Y=R\,\rev(W)^{s+1}\rev(P)\). Then
\[
   G_T(\rev(Y))\ \ge\ (s+1)\,m g_d,\qquad G_T(Y)\ \le\ s\,m c_d+10mn .
\]
\end{enumerate}
\end{theorem}
In \(X'\) and \(\rev(Y)\), the \(s+1\) periods cost exactly \((s+1)mg_d\). In \(X\) and \(Y\), the last \(s\) periods cost exactly \(s mc_d\). The remaining rows in each word cost at most \(10mn\), independently of \(s\). Thus for fixed \(r,d\) both ratios tend to \(g_d/c_d\) as \(s\to\infty\), and \(g_d/c_d\to9/4\) as \(r,d\) grow. Even allowing an additive \(f(n)\), every uniform upper bound on either factor must therefore have coefficient at least \(9/4\). On \(X\) and \(Y\) themselves Greedy is within \(10mn\) of the optimum.

For \(V=W\) or \(V=\rev(W)\), each copy of \(V\) after \(RV\) costs exactly \(mc_d\). Proposition~\ref{prop:secondtree} gives a single initial tree on the same keys from which Greedy attains \(\OPT(V^s)\) from the first copy in either direction. On \(W^s\) the choice between the two initial trees changes Greedy's cost by the factor \(g_d/c_d\). By~\eqref{eq:start} the same choice changes the optimum by at most \(n\).

\paragraph{Upper bounds on stable sequences.}
From the corresponding initial tree, Sadeh and Kaplan bound the competitive ratio by \(2\) on strongly stable sequences and by \(5/2\) on mixed-stable sequences \cite[Theorem~22]{SK}. For general stable sequences that request only leaves of that tree and visit every leaf, their extended version gives a bound of \(4\) \cite[Theorem~25]{SKfull}. A ratio above two is therefore impossible in the strongly stable case from its corresponding tree. The mixed-stable bound leaves that possibility open.

\paragraph{Why the ratio increases.}
In one outer period of \(2r\) requests, Greedy spends \(10r-6\) touches and an optimal tree spends \(5r-2\). Each execution touches each of the \(r\) designated leaves only on its own request. Replace each designated leaf by a child instance on an interval of keys. A request to that leaf now makes one search in the child interval. All other touches in the outer tree are the same. Thus if the original costs are \(G,C\), the outer contributions after the \(r\) substitutions are \(G-r,C-r\). The original ratio approaches two from below. The ratio of the remaining outer contributions approaches \(9/4\).

Two facts let us repeat the substitution. Greedy keeps the same exterior touches, and the new comparator is optimal among \emph{all} BST executions. For the latter we use the interval decomposition of Chalermsook, Chuzhoy, and Saranurak \cite[Theorem~3.3]{CCS}. For the second preparation, the requested outer keys block scans between child intervals. Once a child has received requests to both extreme keys, those keys shield its adjacent spacers.

Jiang, Lecomte, Weinstein, and Yingchareonthawornchai proved related direct-sum theorems for Wilber's lower bounds \cite{JLWY}. Chalermsook, Goswami, Kozma, Mehlhorn, and Saranurak used contiguous permutation blocks to bound the cost of the augmented offline algorithm RGreedy \cite[Theorem~4.1]{CGKMS}. Our child sequences interleave in time. Protection at the substituted leaves lets us compute the exact costs of both Greedy and the optimum.

\paragraph{The bitonic theorem.}
A cyclic bitonic permutation increases from its least to its greatest key and then decreases back to its least. Either part can be a single step. Its limiting offline cost per period is \(2k+\lfloor k/2\rfloor-2\) on \(k\ge2\) requested keys. If we cut the cycle between its two least keys, this cost per period is exact for \emph{every} finite number of copies. Our construction uses this cut, so the bitonic theorem determines the optimum over all trees.

\section{Trees, touch rows, and interval projection}\label{sec:model}
A search for \(x\) may touch any connected set containing the root and \(x\). It costs one touch per node in the set, which necessarily includes the root-to-\(x\) path. The algorithm may rearrange the touched nodes into any BST on the same keys, reattaching the untouched subtrees, or \emph{fringe}, in their original inorder gaps. This permits rotations within the touched set and specifies the final tree of each action. All numerical constants use this distinct-node convention.

Give each key \(v\) initial height \(h(v)=-\mathrm{depth}_T(v)\), with the root at depth zero. At time \(t\), geometric Greedy serves a request for \(x\) by selecting \(x\) and scanning outward from \(x\) in both directions. Each scan starts with threshold \(h(x)\). Whenever an old height strictly exceeds the threshold, select that key and raise the threshold to its height. After both scans, set the selected heights to \(t\). Thus \(z\ne x\) is touched exactly when it is the unique height maximum on the inclusive interval between \(x\) and \(z\). This is the geometric empty-rectangle rule in terms of last touches \cite{DHIKP}. Appendix~\ref{app:equiv} identifies the row with the GreedyFuture search path \cite[Algorithm~1]{SK} for any permitted ties and any prescribed initial tree. Geometric Greedy uses only the history and current request. An online BST can simulate it by rotations with constant-factor overhead \cite{DHIKP}.

A set of points on the \(n\) key columns and the \(|X|\) request rows is \emph{arborally satisfied} if the closed axis-aligned rectangle spanned by any two points in distinct rows and columns contains a third point of the set. For a freely initialized BST, \(\OPT(X)\) equals the minimum cardinality of a satisfied set containing \((x_t,t)\) for every request row \cite{DHIKP}. Appendix~\ref{app:equiv} includes a proof in the cost convention used here.

\begin{lemma}\label{lem:project}
Restricting a satisfied set to a contiguous interval of columns or rows preserves satisfaction. Applying a nondecreasing map to the column coordinates or to the row coordinates also preserves satisfaction, with repeated image points counted once. Furthermore, if two consecutive nonempty rows contain points in columns \(p,q\), then some column between \(p\) and \(q\), endpoints included, occurs on both rows.
\end{lemma}
\begin{proof}
The rectangle spanned by two retained points lies in the restricting interval. A nondecreasing map collapses consecutive columns or rows and relabels the image, so the projection claim follows from Chalermsook, Chuzhoy, and Saranurak \cite[Observation~2.4]{CCS}. We give Lewenstein's direct argument for columns \cite[Lemma~6.3]{ML}. Take two image points in different rows and columns. In their respective rows, choose the rightmost preimage of the left endpoint and the leftmost preimage of the right endpoint. A third point in their original rectangle projects into the image rectangle. It cannot project onto the left endpoint, since it would then be a preimage farther right in the same row. The symmetric argument excludes the right endpoint. Transposition gives the result for row maps.

For the last assertion, if \(p=q\) we are done. Otherwise suppose no column of the intervening closed interval occurs on both rows. Color the occupied columns in that interval by their row. Both colors occur, so two consecutive occupied columns have opposite colors. Their rectangle contains no third point, since the two rows are consecutive among the nonempty rows.
\end{proof}

Unused keys do not change \(\OPT\). For one inequality, collapse their columns monotonically onto adjacent requested columns. For the other, attach the unused keys as fixed subtrees in the inorder gaps of an active-key execution. Each action reattaches the same fringe at the same cost. Prescribing the initial tree gives
\begin{equation}\label{eq:start}
 \OPT(X)\le\OPT_T(X)\le\OPT(X)+n.
\end{equation}
For a nonempty word, a comparator starting at \(T\) can touch the whole tree on its first request and leave it in the state reached by a freely initialized optimum after that request. It can then follow the same execution. The empty word costs zero.

\section{The exact optimum of a bitonic period}\label{sec:bitonic}
Relabel the requested keys \(0,\ldots,k-1\) in increasing order. A cyclic bitonic order, read starting from \(0\), has the form
\[
        0,\quad u_1<\cdots<u_h,\quad k-1,\quad v_j>\cdots>v_1 ,
\]
where the \(u\)'s and \(v\)'s partition the intermediate ranks. A \emph{cut} chooses where to begin reading the cycle as a word. The two least ranks are cyclically adjacent, regardless of the part containing rank \(1\). Call the cut at their common edge the \emph{bottom cut}. For \(k=2\) either cut will do.

\begin{theorem}\label{thm:bitonic}
Let \(W\) be any cut of a cyclic bitonic permutation of \(k\ge2\) keys and put \(Q_k=2k+\lfloor k/2\rfloor-2\). There is a returning comparator of cost \(Q_k\) per period. At the bottom cut, \(\OPT(W^s)=sQ_k\) for all \(s\ge1\). At every cut,
\[
            (s-1)Q_k\ \le\ \OPT(W^s)\ \le\ sQ_k ,
   \qquad \lim_{s\to\infty}\frac{\OPT(W^s)}s=Q_k .
\]
\end{theorem}

\begin{proof}
Put \(b=\lfloor k/2\rfloor\). Use the \(b\) odd ranks \(1,3,\ldots,2b-1\) as pivots. Choose any pivot as root. The smaller pivots form its left spine and the larger pivots its right spine, in each case in order of distance from the root. An even key between two pivots is a leaf under the deeper pivot. An even key outside the pivot range is a leaf of the nearest pivot. Rotating a neighboring pivot to the root preserves this description. The even leaf between the two pivots changes parent to the pivot that is now deeper.

Start immediately after the cyclic visit to \(0\) with root \(1\). On the increasing part, move the root to the least pivot at or above the new request, clamping at the largest pivot. On the decreasing part, move it to the greatest pivot at or below the request, clamping at the smallest pivot. Touch every pivot from the old root to the new root and also the requested key. For an interior even request \(x\) on ascent, the old root is at or to the left of \(x-1\), because the preceding request was smaller. Thus its parent is \(x+1\), the target pivot. On descent the old root is at or to the right of \(x+1\), and its parent is \(x-1\). An exterior even request has its unique neighboring pivot on the touched path. The action is therefore connected, contains the request, and permits the successive root rotations. Over the cycle the root moves from the first pivot to the last and back. There is one starting pivot per row, \(k-b\) additional even leaves, and \(2(b-1)\) crossed pivot edges. The cost is \(k+(k-b)+2(b-1)=Q_k\). The tree returns to its initial state, so the execution can be cut at any row.

For the lower bound, cut the cycle at the bottom. Any \(k\) consecutive rows requesting \(k\) distinct keys contain at least \(2k-1\) points. The requests occupy at least \(k\) columns. By Lemma~\ref{lem:project}, each row after the first contains a point in a column already present on the preceding row. These repeated occurrences account for at least \(k-1\) points beyond the first point in each column. Applying the bound to disjoint copies proves the claim for \(k=2,3\), where \(Q_k=2k-1\).

Suppose \(k\ge4\), and take a minimum satisfied completion of \(W^s\) on the active ranks. The two greatest ranks are consecutive in cyclic time. Removing their requests leaves a bitonic order \(W'\) on \(k-2\) keys. The bottom cut lies between two retained ranks. In each copy, therefore, the two removed rows have a retained predecessor and a retained successor in that same copy. These four-row windows are disjoint across copies, and the induced cut of \(W'\) is again the bottom cut.

Write the four rows of a window as \(u,h_1,h_2,v\), where \(h_1,h_2\) are the rows to be removed, and put \(D=\{k-2,k-1\}\). First delete the columns in \(D\). This deletes the two distinct request points on rows \(h_1,h_2\). By Lemma~\ref{lem:project} the two rows share a column between their requests, hence in \(D\). At least one of the points in that column is distinct from both request points. All three losses lie in \(D\times\{h_1,h_2\}\).

Now merge \(h_1\) into \(u\) and \(h_2\) into \(v\). Before the columns were deleted, rows \(u,h_1\) shared a column \(z\). If \(z\in D\), the deletion also removed \((z,u)\) on a retained row. If \(z\notin D\), both copies of \(z\) survived, and merging the rows loses one of them. This gives a fourth loss in either case. The same argument for \(h_2,v\) gives a fifth. The two boundary losses involve disjoint pairs of rows, even when they occur in the same column. The windows for different copies are disjoint even at \(k=4\). Since the retained columns form an interval and the row map is nondecreasing, Lemma~\ref{lem:project} gives a satisfied completion of \((W')^s\) with at most \(|P|-5s\) points, where \(P\) is the original completion. Hence
\[
              \OPT(W^s)\ \ge\ \OPT((W')^s)+5s .
\]
The recurrence \(Q_k=Q_{k-2}+5\) and the returning comparator give equality by induction. At any other cut, \(s\) copies contain \(s-1\) consecutive copies at the bottom cut. Restricting to these rows gives the lower bound and hence the limit.
\end{proof}

For example, \(0,2,3,6,5,4,1\) is a bottom cut. Removing \(6,5\) leaves \(0,2,3,4,1\). At each step, deleting the two greatest columns and contracting their rows costs five points per copy. The successive optima are \(Q_7=15\), \(Q_5=10\), and \(Q_3=5\). Finite words can distinguish different cuts of the same cycle. The single pass \(0,1,2,3\) costs seven. A right spine attains the \(2k-1\) bound by rotating the successor to the root on each of the first three requests. The cut \(1,2,3,0\) costs eight.

\section{A sweep with protected leaves}\label{sec:sweep}
\begin{figure}[tb]
\centering
\begin{minipage}[c]{.49\linewidth}\centering
\begin{tikzpicture}[x=.43cm,y=.36cm]
  \foreach \x in {0,...,12}{\draw[lightink,line width=.4pt] (\x,.72)--(\x,6.28);}
  \foreach \y in {1,...,6}{\draw[lightink,line width=.35pt] (-.3,\y)--(12.3,\y);}
  \foreach \x/\lab in {0/a_0,1/\ell_0,2/b_0,3/c_0,4/d_0,5/a_1,6/\ell_1,7/b_1,8/c_1,9/d_1,10/a_2,11/\ell_2,12/b_2}
       {\node[below,font=\footnotesize,inner sep=1pt] at (\x,.57) {$\lab$};}
  \foreach \y/\req in {1/b_0,2/b_1,3/b_2,4/a_2,5/a_1,6/a_0}
       {\node[left,font=\footnotesize] at (-.45,\y) {$\req$};}
  \foreach \x/\y in {1/1,3/1,3/2,4/2,6/2,8/2,8/3,9/3,11/3,9/4,11/4,4/5,6/5,8/5,9/5,1/6,3/6,4/6}
       {\draw[touchink,line width=.95pt,fill=white] (\x,\y) circle[radius=2.15pt];}
  \foreach \x/\y in {2/1,7/2,12/3,10/4,5/5,0/6}
       {\fill (\x,\y) circle[radius=2.55pt];}
  \draw[-{Stealth[length=4pt]},thin] (-2.25,.95)--(-2.25,6.12);
  \node[rotate=90,font=\footnotesize] at (-2.82,3.55) {time};
\end{tikzpicture}
\end{minipage}\hfill
\begin{minipage}[c]{.45\linewidth}\centering
\begin{tikzpicture}[x=.73cm,y=.66cm,
 a/.style={circle,draw,inner sep=1pt,minimum size=15pt,font=\footnotesize},
 pathkey/.style={a,draw=touchink,line width=.8pt},
 request/.style={a,fill=touchink,draw=touchink,text=white}]
\node[pathkey] (a1) at (0,2) {$a_1$};
\node[a] (a0) at (-1.65,1) {$a_0$};
\node[pathkey] (a2) at (1.65,1) {$a_2$};
\node[a] (b0) at (-.95,0) {$b_0$};
\node[request] (b1) at (.82,0) {$b_1$};
\node[a] (b2) at (2.5,0) {$b_2$};
\draw (a1)--(a0) (a0)--(b0) (a2)--(b2);
\draw[touchink,line width=.9pt] (a1)--(a2)--(b1);
\end{tikzpicture}
\end{minipage}
\caption{Left, one Greedy period for \(r=3\), read from bottom to top. Filled dots are requests and open circles are additional touches. The six row costs sum to 24. Right, the optimal comparator just before \(b_1\). It searches \(a_1,a_2,b_1\) and rotates \(a_2\) to the root. The \(b_i\)'s remain leaves.}\label{fig:sweep}
\end{figure}
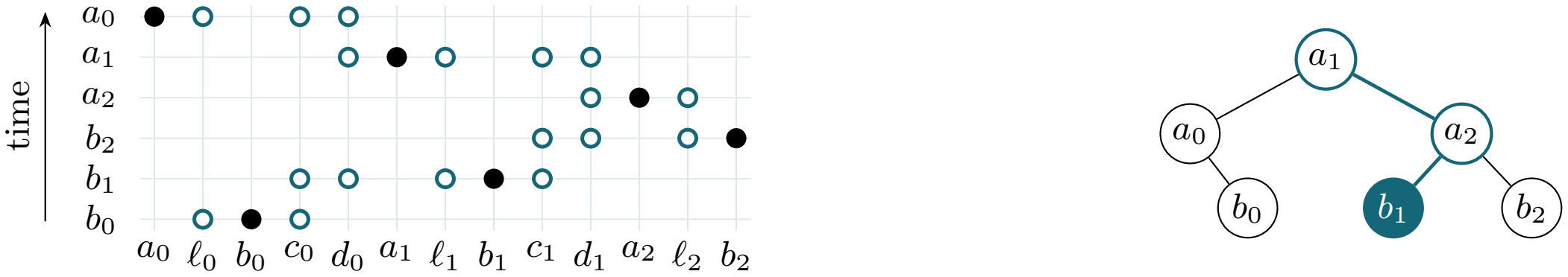

Fix \(r\ge2\). In cell \(i\) place the keys \(a_i,\ell_i,b_i,c_i,d_i\) in this order, for \(0\le i<r\), omitting \(c_{r-1},d_{r-1}\). All keys of cell \(i\) precede all keys of cell \(i+1\). Only \(a_i,b_i\) are requested. Call the other \(3r-2\) keys \emph{spacers}. Figure~\ref{fig:sweep} shows the six requests for \(r=3\). In general the period is
\begin{equation}\label{eq:sweep}
        W_r=b_0 b_1\cdots b_{r-1}\ a_{r-1}a_{r-2}\cdots a_0.
\end{equation}
Its active ranks are \(a_i=2i,\ b_i=2i+1\), so the cut immediately before \(b_0\) is the bottom cut. Theorem~\ref{thm:bitonic} gives
\begin{equation}\label{eq:outeropt}
                    \OPT(W_r^s)=(5r-2)s.
\end{equation}
To substitute smaller instances at the \(b_i\)'s, we need their exact touch rows in Greedy and an optimal execution that keeps them as leaves.

\begin{lemma}\label{lem:sweeprows}
There is an initial BST on the \(5r-2\) stored keys for which Greedy spends \(10r-6\) touches per copy of \(W_r\), including the first. Each \(b_i\) is a leaf initially and is touched only on its own request. Each immediate neighbor of \(b_i\) has height at least that of \(b_i\) throughout and strictly greater height just before every request to \(b_i\).
\end{lemma}
\begin{proof}
Make all spacers an increasing right spine and attach the active keys as leaves in their unique inorder gaps. Every active key lies below its one or two immediately neighboring spacers. Say that a height profile is ready for the increasing half if
\begin{enumerate}
\item the spacer heights are weakly decreasing from left to right, and \(h(d_{i-1})>h(\ell_i)\) for \(1\le i<r\),
\item every active key has height at most that of each of its immediate spacer neighbors, with strict inequalities for the \(b_i\)'s.
\end{enumerate}
The initial heights on the spacer spine and its leaves satisfy both conditions. Every profile satisfying them gives the following touch sets on the increasing half.
\[
\begin{array}{c|l|c}
\text{Request}&\text{Other keys touched}&\text{Row cost}\\ \hline
 b_0 & \ell_0,\ c_0 &3\\
 b_i\quad(1\le i\le r-2)&\ell_i,\ d_{i-1},\ c_{i-1},\ c_i&5\\
 b_{r-1}&\ell_{r-1},\ d_{r-2},\ c_{r-2}&4
\end{array}
\]
At \(b_0\) the left neighbor \(\ell_0\) shields \(a_0\), and \(c_0\) is at least as high as every key to its right. For the induction step, all keys strictly to the right of \(c_{i-1}\) still have their initial heights for this half. The left scan from \(b_i\) touches \(\ell_i\), skips \(a_i\), then touches the strictly higher \(d_{i-1}\) and finally \(c_{i-1}\). This last key was touched on the preceding row, so no key farther left can exceed its height. On the right, \(c_i\), when present, is the only touch since its old height dominates the tail. For \(r=2\) only the two boundary rows occur.

If \(\tau_i\) is the time of the request to \(b_i\), the last-touch heights at the end of this half are
\[
 h(b_i)=h(\ell_i)=\tau_i\quad(0\le i<r),\qquad
 h(c_i)=h(d_i)=\tau_{i+1}\quad(0\le i<r-1).
\]
Reflect the key order by the involution \(a_i\leftrightarrow b_{r-1-i}\), \(\ell_i\leftrightarrow\ell_{r-1-i}\), and \(c_i\leftrightarrow d_{r-2-i}\) wherever the spacers exist. In the reflected order the spacer heights weakly decrease, since the \(\tau_i\)'s increase. The strict inequality in the first readiness condition becomes \(h(c_i)=\tau_{i+1}>\tau_i=h(\ell_i)\) for \(0\le i<r-1\). For the second condition, each \(b_i\) just served is at most as high as either adjacent spacer. Each \(a_i\) to be served is strictly lower than its adjacent spacers, since the ascent touched every spacer and none of these keys. Thus \(a_{r-1}\) plays the role of the first request \(b_0\). Reflection preserves the strict comparisons used by the scan, so the descent follows the reflected touch table. Reflecting once more restores readiness for the next ascent.

Each half costs \(3+5(r-2)+4=5r-3\). Whenever \(b_i\) is requested, its immediate spacers are touched on the same row. Between such requests, the height of \(b_i\) stays fixed and the heights of its spacers can only increase.
\end{proof}

\begin{lemma}\label{lem:outercmp}
On the active alphabet, \(W_r\) has a returning optimal comparator that keeps every \(b_i\) a leaf and touches it only on its own request.
\end{lemma}
\begin{proof}
Use the \(a_i\)'s as pivots. In state \(j\) the root is \(a_j\). The smaller pivots form its left spine and the larger ones its right spine. Attach \(b_i\), for \(i<r-1\), to the deeper of \(a_i,a_{i+1}\), and attach \(b_{r-1}\) as the right child of \(a_{r-1}\). Starting in state \(1\), perform the following actions in order.
\[
\begin{array}{c|l|c}
\text{Request}&\text{Touched set}&\text{Next root}\\ \hline
 b_0 & a_1,a_0,b_0 & a_1\\
 b_i\ (1\le i\le r-2)& a_i,a_{i+1},b_i & a_{i+1}\\
 b_{r-1}& a_{r-1},b_{r-1} & a_{r-1}\\
 a_i\ (i=r-1,\ldots,2)& a_i,a_{i-1} & a_{i-1}\\
 a_1 & a_1 & a_1\\
 a_0 & a_1,a_0 & a_1
\end{array}
\]
Each change of root takes one rotation with the neighboring pivot. The intervening leaf stays under the deeper pivot. Each touched set is connected, includes the root and request, and touches a designated leaf only on its request. The two halves cost \(3r-1\) and \(2r-1\) and return the tree to state \(1\), attaining~\eqref{eq:outeropt}.
\end{proof}

For \(r\ge3\), the Greedy rows at \(b_0\) and \(b_{r-1}\) are disjoint. Search paths in a fixed BST contain its root, so GreedyFuture changes its tree on these words. The two rows remain disjoint when the leaves are replaced in Section~\ref{sec:compose}. The optimum must restructure as well. A BST has at most \(2^j\) keys at depth \(j\), so a fixed tree pays at least \(\sum_{i=1}^{2r}(\lfloor\log_2 i\rfloor+1)\) for the \(2r\) distinct requests of a period. This sum is \(14>13\) at \(r=3\) and gains at least six whenever \(r\) increases by one. It therefore exceeds \(5r-2\) for every \(r\ge3\), and it grows as \(2r\log_2r\).

The unsubstituted sweep has limiting ratio at most \((10r-6)/(5r-2)<2\) for every initial tree and any number of unused keys in the gaps. The Greedy cost above is already the maximum in the limit. Appendix~\ref{app:single} proves a bound of two even for walks that turn in arbitrary cells. Appendix~\ref{app:layouts} computes Greedy's cost for the analogous spacer layout for each split of a bitonic word into its two monotone parts. Substitution changes both the universe and the request order.

\section{Substitution at a leaf}\label{sec:compose}
In an outer word \(S\), replace selected keys \(b\) by disjoint ordered intervals \(I_b\). On successive visits to \(b\), request successive letters of a word \(X_b\) on \(I_b\). All other outer keys remain singletons. The expanded word \(X\) still has length \(|S|\), and the words at different leaves can interleave throughout \(X\).

An outside scan touches an interval of unrequested keys exactly when its maximum height exceeds the incoming threshold \cite[Lemma~6.1]{ML}. Here a substituted interval \(I_b\) receives requests of its own. Under the boundary conditions below, each visit reproduces the child's isolated search inside \(I_b\) and the outer search outside it.

\begin{lemma}[Greedy substitution]\label{lem:greedycomp}
Suppose each expanded key \(b\) is touched by the outer Greedy execution only on requests to \(b\). Suppose its immediate neighboring keys, on the sides that exist, are unexpanded. Their heights are always at least \(h(b)\), and they are strictly higher just before each request to \(b\). Start the profile on \(I_b\) with maximum equal to the old initial height of \(b\), preserving all other outer heights. Then on a visit to \(I_b\) the touch row there is exactly its isolated Greedy row, and the exterior touches are precisely those of the corresponding outer search other than \(b\). The interval receives no touches on other rows. Consequently if \(L\) searches use expanded keys, then
\[
                    G(X)=G(S)+\sum_b G(X_b)-L .
\]
Here each term uses its indicated initial profile. If the outer and inner starts are BSTs and the expanded keys are outer leaves, the combined start can also be a BST.
\end{lemma}
\begin{proof}
We maintain two equalities. Each unexpanded key has its height from the outer execution, and \(\max_{I_b}h\) equals the outer height of \(b\). A scan from outside \(I_b\) starts at its near neighbor or encounters that neighbor before entering the interval. Its threshold is then at least \(\max_{I_b}h\), so it passes the interval without a touch, just as the outer scan passes the old leaf.

Fix a child interval \(I_b\), with visits at global times \(t_1<t_2<\cdots\). Match its initial heights to those of an isolated execution in their weak order, keeping all ties. Match each later local time \(j\) to its global time \(t_j\). Both clocks run strictly forward, and all new times exceed all initial heights. The matching therefore preserves strict comparisons and ties. Just before visit \(t_j\), a key in the interval either retains its initial height or records the global time of its last local touch. The shielding argument above ensures that a request outside the interval changes neither value. Thus a scan within \(I_b\) makes exactly the comparisons of local row \(j\), even at a tied maximum.

When a scan leaves \(I_b\), its threshold is at most the old interval maximum. The boundary neighbor is strictly higher, so the scan and the outer scan from \(b\) both select it and continue with the same threshold. The neighbors of any farther expanded intervals shield them in turn. After the update, the outer height of \(b\) and the maximum height in \(I_b\) both equal \(t_j\). This restores the invariant. Applying the same time matching separately in each child and adding the row costs gives the formula. For BST starts, graft the child tree at the outer leaf. This shifts every initial child depth by the same amount and puts its maximum height at the old height of \(b\).
\end{proof}

Lemma~\ref{lem:split} is the split inequality of Chalermsook, Chuzhoy, and Saranurak \cite[Theorem~3.3]{CCS}. Their semi-permutation allows repeated key columns and has at most one request per row. They count auxiliary points. We include the proof for completeness, counting all touches.

\begin{lemma}[Interval projection]\label{lem:split}
Partition the keys into intervals \(I_1,\ldots,I_j\). Let \(S\) be the word of interval labels and let \(X_i\) be the subsequence inside \(I_i\). Then
\[
                    \OPT(X)\ \ge\ \OPT(S)+\sum_i\OPT(X_i)-|X|.
\]
\end{lemma}
\begin{proof}
Take a minimum satisfied completion \(P\) of \(X\). Let \(B\) count pairs \((t,i)\) such that row \(t\) has a point in \(I_i\) but its request is elsewhere. Contracting each interval to its label gives a satisfied completion of \(S\) with exactly \(|X|+B\) points. Thus \(\OPT(S)\le |X|+B\).

Restrict to \(I_i\) and merge consecutive rows in groups, one request to \(I_i\) per group. Assign each intervening or trailing row to the preceding local request and any leading rows to the first local request. Row contraction preserves satisfaction by Lemma~\ref{lem:project}. Merging the \(h\) nonempty rows of a group loses at least \(h-1\) points, since consecutive nonempty rows share a column. This accounts for one loss for each nonempty row whose request lies outside \(I_i\). If \(X_i\) is empty, discard the entire strip, losing at least one point per nonempty row. Hence \(\sum_i\OPT(X_i)\le |P|-B\). Adding the two bounds proves the inequality.
\end{proof}

\begin{lemma}[Attaining the projection bound]\label{lem:optcomp}
Suppose an optimal outer execution on the active keys keeps each expanded key a leaf throughout and touches it only on its own requests. Then
\[
                    \OPT(X)=\OPT(S)+\sum_b\OPT(X_b)-L .
\]
If the outer execution and all local optimal executions return at the end of their respective words, there is a returning global optimum.
\end{lemma}
\begin{proof}
Replace each designated leaf of the active-key tree by an initial optimal tree for its local word. On a visit to \(b\), touch the outer nodes other than \(b\) and the nodes touched by the local search. The local search touches its root at the old attachment of \(b\). The union is therefore connected, contains the global root and the requested key, and has size equal to the sum of the two costs minus one. Rearrange the outer touched nodes as prescribed and attach the rearranged inner tree at the new position of \(b\). This preserves the ordered fringe both inside and outside the interval. On other rows the inner tree remains an intact fringe subtree, even when its parent changes. The same construction applies to a one-node outer tree.

Reattach globally unused keys in their inorder gaps as in Section~\ref{sec:model}. This gives the claimed cost, and the combined tree returns whenever the outer and inner trees do. In Lemma~\ref{lem:split} the singleton blocks contribute one per unexpanded visit, or \(|X|-L\) in total. The lower bound thus equals the cost of the constructed execution.
\end{proof}

\section{The recursive construction}\label{sec:recursion}
Let \(W_{r,0}\) be the one-letter word on one key. At depth \(d\ge1\), use the outer tree from Lemma~\ref{lem:sweeprows} and replace each \(b_i\) by a disjoint inorder copy of the depth-\((d-1)\) tree. Let \(X_i[j]\) denote the \(j\)-th request of the local copy of \(W_{r,d-1}\) at \(b_i\). For \(j=1,\ldots,m_{d-1}\), in this order, execute the lap
\begin{equation}\label{eq:lap}
      X_0[j],\,X_1[j],\,\ldots,\,X_{r-1}[j],\,
                      a_{r-1},a_{r-2},\ldots,a_0 .
\end{equation}
This defines the tree and word \(T_{r,d},W_{r,d}\). Each lap advances every one of the \(r\) local words by one letter, so the period length is \(m_d=2r\,m_{d-1}=(2r)^d\). For the number \(n_d\) of stored keys we have \(n_0=1\) and \(n_d=4r-2+r n_{d-1}\). In addition to the child intervals, the outer tree retains the \(r\) keys \(a_i\) and all \(3r-2\) spacers.

\begin{proof}[Proof of the period costs in Theorem~\ref{thm:main}]
We induct on depth for all repetition counts, keeping a returning optimum. At \(d=0\) the one-key tree gives \(g_0=c_0=1\). At depth \(d\), repeating the word \(s\) times gives \(s m_{d-1}\) outer laps and \(s\) complete periods in each of the \(r\) children. Lemma~\ref{lem:sweeprows} gives the protection needed for Greedy substitution in Lemma~\ref{lem:greedycomp}. The returning outer optimum of Lemma~\ref{lem:outercmp} keeps the designated keys as leaves, as required by Lemma~\ref{lem:optcomp}. By induction, each child has a returning optimum for \(s\) copies. Subtracting one common touch for each of the \(r\) substituted visits per lap gives
\begin{align*}
G_{T_{r,d}}(W_{r,d}^s)
   &= s m_{d-1}(10r-6-r)+r\,s m_{d-1}g_{d-1},\\
\OPT(W_{r,d}^s)
   &= s m_{d-1}(5r-2-r)+r\,s m_{d-1}c_{d-1}.
\end{align*}
Repeating each child's returning one-period schedule makes the global comparator return after every full period. Dividing by \(s m_d\) gives
\begin{equation}\label{eq:rec}
    g_d=\frac{9r-6}{2r}+\frac{g_{d-1}}2,\qquad
    c_d=\frac{4r-2}{2r}+\frac{c_{d-1}}2.
\end{equation}
The recurrences have fixed points \(9-6/r\) and \(4-2/r\). In each recurrence the difference from its fixed point halves at every level. With the base values, this gives~\eqref{eq:means}.
\end{proof}

\paragraph{The first two levels for \(r=4\).}
At depth one the period has eight requests on 18 keys. Greedy pays 34 touches and the optimum pays 18. At depth two a copy of this instance replaces each of the four outer \(b_i\)'s, leaving 14 outer keys. Equation~\eqref{eq:lap} gives eight laps on \(14+4\cdot18=86\) keys. The respective costs for Greedy and the optimum on the 64 requests are
\[
  8(34-4)+4\cdot34=376,\qquad
  8(18-4)+4\cdot18=184.
\]
The ratio is \(47/23>2\). On every period Greedy pays eight touches more than twice the optimum. Figure~\ref{fig:leveltwo} gives the search order. For the parameter choices in Table~\ref{tab:levels}, the number of distinct requested keys satisfies \(k_0=1\) and \(k_d=r+r k_{d-1}\).

\begin{figure}[tbp]
\centering
\begin{tikzpicture}[x=1.28cm,y=.38cm,inner sep=1.5pt,font=\small]
  \fill[lightink!42,rounded corners] (-.43,.58) rectangle (3.43,8.46);
  \draw[touchink,thin] (3.78,.75)--(3.78,8.35);
  \foreach \j/\letter in {1/b_0,2/b_1,3/b_2,4/b_3,5/a_3,6/a_2,7/a_1,8/a_0}{
    \node[anchor=east] at (-.58,9-\j) {\j};
    \foreach \i in {0,1,2,3}{\node at (\i,9-\j) {$\letter$};}
  }
  \node[anchor=east,font=\footnotesize\bfseries] at (-.58,9.25) {Lap};
  \foreach \i in {0,1,2,3}{\node at (\i,9.25) {$I_{\i}$};}
  \node[align=center,font=\footnotesize\bfseries] at (5.06,9.25) {Outer requests};
  \node[align=center] at (5.06,4.58) {$a_3,a_2,a_1,a_0$\\[2pt]\footnotesize on every lap};
\end{tikzpicture}
\caption{One depth-two period for \(r=4\). Read the laps from top to bottom. On each lap read across the four child intervals from left to right, then serve the four outer requests. A letter inside column \(I_i\) denotes a key local to that interval. Each column completes its own eight-letter sweep.}\label{fig:leveltwo}
\end{figure}

\begin{table}[tbp]
\centering
\caption{Costs of one period for the uniform construction. The \(k\) requested keys are distinct.}\label{tab:levels}
\vspace{.35em}
\begin{tabular}{@{}rrr r r r r r@{}}
\toprule
\(r\)&\(d\)&Stored \(n\)&Requested \(k\)&Length \(m\)&Greedy&\(\OPT\)&Ratio\\
\midrule
3&1&13&6&6&24&13&\(24/13\)\\
4&1&18&8&8&34&18&\(17/9\)\\
3&2&49&21&36&198&99&\(2\)\\
4&2&86&36&64&376&184&\(47/23\)\\
3&3&157&66&216&1350&657&\(150/73\)\\
4&3&358&148&512&3424&1632&\(107/51\)\\
\bottomrule
\end{tabular}
\end{table}

\begin{proof}[Proof of Corollary~\ref{cor:trade}]
Fix \(r,d\) in the proposed inequality, substitute \(W_{r,d}^s\), divide by \(s m_d\), and send \(s\) to infinity. This gives \(g_d\le a c_d+b\), also for the same-start comparator by~\eqref{eq:start}. Now let \(r,d\) grow. The limiting values in~\eqref{eq:means} are 9 and 4, so \(4a+b\ge9\). In particular, writing \(q=2^{-d}\) gives \(g_d-2c_d=(1-2/r)(1-q)-q\to1\). Choose finite \(r,d\) with this difference at least \(1-\varepsilon\) and repeat their word arbitrarily often. The same argument at \(b=0\) permits any additive allowance \(o(|X|)\) for each fixed universe.
\end{proof}

\paragraph{Rate as a function of universe size.}
By~\eqref{eq:means}, the finite ratio satisfies
\[
  \frac94-\frac{g_d}{c_d}=
      \frac{6(1-2^{-d})/r+5\cdot2^{-d}}{4c_d}.
\]
For \(r=2^d\) and \(d\ge1\), the recurrence for \(n_d\) gives
\(r^d\le n_d=r^d+(4r-2)(r^d-1)/(r-1)\le7r^d\).
Thus on this family the ratio is \(9/4-O(2^{-\sqrt{\log_2 n_d}})\).

\subsection{How many keys suffice to exceed two?}\label{sec:small}
Let \(\rho_{\rm store}(n)\) be the supremum of the limiting ratios on periodic inputs with at most \(n\) stored keys. Define \(\rho_{\rm req}(k)\) analogously for at most \(k\) distinct requested keys and arbitrary finite storage. Each witness chooses a legal starting BST for Greedy and keeps that choice for all repetition counts. Both suprema allow words \(PW^s\) with a fixed prefix \(P\) and \(s\to\infty\). For \(\rho_{\rm req}\) the budget counts all distinct keys in \(P\) or \(W\). We use the freely initialized root-connected optimum. By~\eqref{eq:start} the same limits hold for a prescribed comparator start.

Lewenstein's bound in terms of the number of requested keys \cite[Theorem~1.2]{ML} gives \(\rho_{\rm req}(k)=O(\log\log(k+2))\). Since \(\OPT(PW^s)\ge s|W|\), the additive \(O(n)\) term vanishes in the limiting ratio for each fixed \(n,P,W\). Table~\ref{tab:small} gives the exact ratios for \(2\le k\le7\).

\begin{table}[htbp]
\centering
\caption{Recurrent ratios for small instances. Each entry has an exhaustive upper certificate and a matching periodic word.}\label{tab:small}
\vspace{.35em}
\begin{tabular}{@{}l*{8}{c}@{}}
\toprule
Stored keys \(n\)&3&4&5&6&7&8&9&10\\
\(\rho_{\rm store}(n)\)&\(4/3\)&\(7/5\)&\(8/5\)&\(8/5\)&\(18/11\)&\(7/4\)&\(7/4\)&\(9/5\)\\
\midrule
Requested keys \(k\)&2&3&4&5&6&7&&\\
\(\rho_{\rm req}(k)\)&\(4/3\)&\(8/5\)&\(7/4\)&\(9/5\)&\(24/13\)&\(19/10\)&&\\
\bottomrule
\end{tabular}
\end{table}

The boundary values are \(\rho_{\rm req}(1)=\rho_{\rm store}(1)=\rho_{\rm store}(2)=1\). Appendix~\ref{app:finite} gives the finite reduction and the verifier for Table~\ref{tab:small}. For \(2\le k\le6\) the value \(\rho_{\rm req}(k)\) equals \((2Q_k-2)/Q_k\), the largest ratio of the bitonic layouts in Proposition~\ref{prop:bitlayout}. For \(k=7\) those layouts give only \(28/15\). The seven-key entry comes instead from the period
\[
 (15,13,6,1,3,1,15,3,13,8,6,1,3,10)
\]
on 15 stored keys. After preparing the spacer-spine tree with \((3,10)\) as in Appendix~\ref{app:finite}, Greedy spends 57 touches per period, beginning with the first. A returning comparator spends 30. The exhaustive certificate gives the matching upper bound \(\rho_{\rm req}(7)\le19/10\).

\begin{proposition}\label{prop:compact}
There is a starting BST on 47 stored keys and an eight-request preparation after which Greedy pays 2602 on every repetition of a 480-request word. The preparation and the period together request 21 distinct keys. Its free optimum on \(s\) full periods is exactly \(1300s\). In particular its limiting ratio is \(1301/650>2\).
\end{proposition}
\begin{proof}
Take the four protected leaves of the \(r=4\) sweep. In their places insert the bitonic layouts of Proposition~\ref{prop:bitlayout} on \(3,4,5,5\) active ranks. In local zero-based ranks, the words of the first two children are \((1,2,0)\) and \((1,3,2,0)\). Each of the last two children uses \((1,3,4,2,0)\). Each word starts at the bottom cut. Their numbers of doubled gaps are \(0,1,1,1\). The respective storage sizes are \(5,8,10,10\), their Greedy costs are \(8,14,18,18\), and by Theorem~\ref{thm:bitonic} their returning optimum costs are \(5,8,10,10\). Thus the universe has \(14+5+8+10+10=47\) keys and the word requests \(4+3+4+5+5=21\) of them.

Graft the spacer-spine trees of Proposition~\ref{prop:bitlayout} at the four leaves. Use one preparation lap to request local rank zero in each child, followed by the ordinary four outer requests. This lap costs \(30+4\cdot2=38\) Greedy touches from the grafted tree, since each local preparation touches rank zero and its first spacer. Every preparation letter also occurs in the period. Then run \(\mathrm{lcm}(3,4,5)=60\) full outer laps, advancing each child cyclically by one letter per lap as in~\eqref{eq:lap}. Each lap contributes \(34-4=30\) Greedy touches and \(18-4=14\) comparator touches outside the children. The child period counts are \(20,15,12,12\). Lemmas~\ref{lem:greedycomp} and~\ref{lem:optcomp} give, respectively,
\[
 \begin{aligned}
 G&=60\cdot30+20\cdot8+15\cdot14+24\cdot18=2602,\\
 C&=60\cdot14+20\cdot5+15\cdot8+24\cdot10=1300 .
 \end{aligned}
\]
Each of the four children completes a whole number of periods. At the chosen cuts the child optima and the outer optimum are exact for every repetition count. The projection lower bound therefore matches the returning execution, giving \(\OPT(W^s)=1300s\) on the periodic suffix. The fixed preparation adds only a bounded cost.
\end{proof}

Among all single sweeps with bitonic children and the specified starts, a ratio strictly above two requires at least 47 stored and 21 requested keys (Proposition~\ref{prop:familyminimum}). The construction attains both minima, over all arities and child sizes. At minimum storage the child sizes and doubled-gap counts are unique up to permutation. Four children of four ranks each, each with one doubled gap, give exactly two on 46 stored and 20 requested keys.

On the same 47 stored keys the periodic suffix can also be forced from \emph{every} initial BST by a 208-request prefix. Use Lemma~\ref{lem:prepare} on the ten outer spacers (40 requests), then use 21 whole eight-request laps. In each child with \(b\in\{2,4,5,5\}\) spacers, use \(20-4b\) visits at rank zero, the lemma's \(4b\) spacer visits, and one final visit at rank zero. The local clocks of Lemma~\ref{lem:greedycomp} preserve this order, and the strictly decreasing spacer heights and domination of adjacent active keys give the starting inequalities of Proposition~\ref{prop:bitlayout}. Hence \(40+21\cdot8=208\) requests force cost 2602 on each subsequent period. This longer prefix requests spacers and uses the stored-key budget.

Let \(n_*\) and \(k_*\) be the least stored and requested sizes, respectively, at which a recurrent ratio strictly above two is possible. Table~\ref{tab:small} and Proposition~\ref{prop:compact} give
\[
                       11\le n_*\le47,\qquad 8\le k_*\le21 .
\]
Both thresholds remain open. Section~\ref{sec:deletion} gives a preparation for \(W_{r,d}\) after which Greedy touches no spacer and pays the exact optimum on every further period.

\section{Forcing the execution from every initial tree}\label{sec:force}
We give a prefix that prepares the first increasing half from arbitrary finite initial heights. The first new timestamp is later than every initial height, so the same argument applies inside an interval already touched. Here the distinguished keys are the spacers. In Section~\ref{sec:deletion} they will be the pivots \(a_i\).

\begin{lemma}\label{lem:prepare}
List at least two distinguished keys \(z_1<\cdots<z_h\). In decreasing order, request each one twice consecutively, and then repeat that doubled pass once. At the end,
\(h(z_1)>h(z_2)>\cdots>h(z_h)\), and each \(z_i\) is strictly higher than every key in its adjacent open intervals up to the next distinguished key or the end of the universe.
\end{lemma}
\begin{proof}
A double request makes its key the unique global maximum. The first request makes the key a maximum, and the second touches it alone. In the first pass let \(u=z_i<v=z_{i+1}\). Immediately before the first request to \(u\), the key \(v\) is the unique maximum. Hence the right scan reaches \(v\), and afterward both \(u\) and \(v\) weakly dominate everything in \((u,v)\). Doubling \(u\) makes it strictly higher than \(v\). The rest of the pass is to the left of \(u\), so no point inside \((u,v)\) is touched again in this pass. The same one-sided argument applies beyond either extreme after that extreme is doubled. Thus both boundaries weakly dominate each internal open interval at the start of the second pass.

No request in the second pass touches a key in an open interval. A scan toward the interval either starts at its boundary or reaches the boundary first, and the boundary is at least as high as any key inside. The pass updates every distinguished key, making these inequalities strict. For \(i>1\), the last touch of \(z_i\) comes on the first of the two requests to \(z_{i-1}\). The second makes \(z_{i-1}\) strictly higher, and all remaining requests are to its left. The last key doubled is \(z_1\). This gives the strict order of last-touch times.
\end{proof}

\begin{proof}[Completion of Theorem~\ref{thm:main}]
We induct on \(d\), constructing one prefix that works from \emph{every} finite initial height profile. At \(d=0\) the only key is touched on every request, so \(P_0\) is empty. At depth \(d\ge1\), begin \(P_d\) with the two doubled passes of Lemma~\ref{lem:prepare} on the \(3r-2\) outer spacers. These passes may touch keys inside the children. Retain the resulting local heights and represent each child interval in the outer profile by its maximum. Every adjacent spacer is strictly higher than this maximum. Spacer heights strictly decrease from left to right, and each spacer is strictly higher than its adjacent \(a_i\)'s. The outer profile therefore satisfies both readiness conditions in Lemma~\ref{lem:sweeprows}. Its touch table and Lemma~\ref{lem:greedycomp} apply from the first outer lap for any choice of local requests, and each complete lap restores readiness.

The second phase uses \(|P_{d-1}|\) whole laps. On lap \(j\) each child receives the \(j\)-th letter of \(P_{d-1}\) on its unique visit. The lap ends with the usual descending \(a\)-requests. By Lemma~\ref{lem:greedycomp}, each child runs exactly as it would in isolation from the heights left by the first phase. The induction hypothesis supplies the \emph{same} preparation \(P_{d-1}\) for all these profiles. At the end of the last lap all children have completed their preparations and the outer sweep is ready again. For \(d=1\) there are no second-phase laps and the children are singletons. Now \(W_{r,d}^s\) supplies \(s\) full periods in every child and \(s m_{d-1}\) outer laps. Adding their row costs as in~\eqref{eq:rec} gives the suffix cost for every \(s\ge1\).

The length satisfies
\[
 |P_d|=4(3r-2)+2r|P_{d-1}|
      =\frac{4(3r-2)}{2r-1}\big((2r)^d-1\big)<6m_d.
\]
\end{proof}

For every initial tree \(T\), the cost \(G_T(P_dW_{r,d}^s)\) is \(s m_d g_d\) plus the fixed prefix cost. Restricting a satisfied completion to the suffix bounds the offline cost of the whole word below by \(s m_d c_d\). For an upper bound, pay at most \(n_d\) per prefix request and install the suffix comparator's starting tree on the last such request. For an empty prefix use~\eqref{eq:start}. The suffix alone has free optimum \(s m_dc_d\). With a nonempty prefix, the two bounds for the whole word differ by at most \(n_d|P_d|\), independently of \(s\). For either initialization convention the ratio tends to \(g_d/c_d\).

Together the prefix and one period request every stored key. At each level the prefix visits the outer spacers and prepares the children. The period then visits every \(a_i\) and completes the word in each child. For \(d\ge1\) take \(P_d W_{r,d}^{s}\) itself as a repeating period. From every starting profile Greedy pays at least \(s m_d g_d\) per such period. A returning comparator pays at most \(s m_d c_d+n_d|P_d|\). It starts in the suffix tree, resets to that tree on the last prefix row, and returns after the suffix. Equation~\eqref{eq:start} covers a prescribed comparator start. Choosing \(s\) sufficiently large gives any target ratio below \(g_d/c_d\) with every key recurrent.

\section{Deletion, reversal, and the initial tree}\label{sec:deletion}
The word \(W=W_{r,d}\) costs Greedy \(m_dg_d\) per copy from the tree of Theorem~\ref{thm:main}. From a second tree Greedy pays the optimum \(m_dc_d\) from the first copy onward, for both \(W\) and \(\rev(W)\). From an arbitrary tree, fix \(V=W\) or \(V=\rev(W)\) and serve the word \(R_d\) of fewer than \(3m_d\) requests to keys of \(W\). The next copy of \(V\) costs exactly \(m_dc_d\) touches on requested keys and may also touch spacers. After \(R_dV\), a preparation of length less than \(4m_d\), each further copy costs exactly \(m_dc_d\) in total. Comparing these executions gives Theorem~\ref{thm:delrev}.

\paragraph{Pivots, blocks, and laps.}
Fix \(d\ge1\) and consider the layout of Section~\ref{sec:recursion}. Call the outer keys \(a_0<\cdots<a_{r-1}\) \emph{pivots}, and write \(I_i\) for the interval of keys that replaced \(b_i\). At depth one \(I_i=\{b_i\}\). The \emph{block} \(B_i\) consists of the keys strictly between \(a_i\) and \(a_{i+1}\) when \(i<r-1\), and of the keys greater than \(a_{r-1}\) when \(i=r-1\). Thus \(B_i\) contains \(\ell_i\), the interval \(I_i\), and the spacers \(c_i,d_i\) when they exist. The pivots \(a_i,a_{i+1}\) \emph{bound} \(B_i\) for \(i<r-1\), and \(a_{r-1}\) alone bounds \(B_{r-1}\). A \emph{forward lap} requests one key in each of \(B_0,\ldots,B_{r-1}\), in this order, and then \(a_{r-1},\ldots,a_0\). A \emph{reversed lap} requests \(a_0,\ldots,a_{r-1}\) and then one key in each of \(B_{r-1},\ldots,B_0\). By~\eqref{eq:lap}, the word \(W_{r,d}\) consists of \(m_{d-1}\) forward laps. Its reversal \(\rev(W_{r,d})\) consists of \(m_{d-1}\) reversed laps and delivers to each \(I_i\) the letters of \(\rev(W_{r,d-1})\).

A height profile is \emph{pivot-ready} if
\begin{enumerate}
\item \(h(a_0)\ge h(a_1)\ge\cdots\ge h(a_{r-1})\), and
\item no key of a block is higher than a pivot bounding that block.
\end{enumerate}
It is \emph{strictly pivot-ready} if, in addition, every key of a block is strictly lower than each pivot bounding it.

\begin{lemma}[Laps]\label{lem:laps}
Run a forward lap from a strictly pivot-ready profile, or a reversed lap from a pivot-ready profile. A request to a key of \(B_i\) touches the pivots bounding \(B_i\) and otherwise only keys of \(B_i\). The touched keys of \(B_i\) are exactly those of the Greedy row of \(B_i\) regarded as a universe by itself. In a forward lap the request at \(a_i\) touches \(a_i\), and \(a_{i+1}\) if \(i<r-1\), and nothing else. In a reversed lap it touches \(a_i\), and \(a_{i-1}\) if \(i>0\), and nothing else. Either lap touches pivots exactly \(4r-2\) times. A forward lap ends strictly pivot-ready, and a reversed lap ends pivot-ready.
\end{lemma}
\begin{proof}
Until a scan leaves \(B_i\), it sees precisely the heights of the isolated run on \(B_i\). This identifies the touches within \(B_i\). We count those outside \(B_i\) separately for each reading direction.

\emph{Forward lap.} Let \(\tau_i\) be the time of the request in \(B_i\). We claim that just before \(\tau_i\) nothing to the right of \(a_i\) has changed during the lap, and that \(a_i\) has the newest timestamp if \(i\ge1\). This is vacuous for \(i=0\). The scan to the left leaves \(B_i\) with the height of some key of \(B_i\) as its threshold. It therefore selects \(a_i\), which is strictly higher. Nothing lies to the left of \(a_0\), and for \(i\ge1\) nothing is higher than \(a_i\). If \(i<r-1\), the scan to the right likewise selects \(a_{i+1}\). By the two readiness conditions, no key to the right of \(a_{i+1}\) is higher than \(a_{i+1}\), so the scan selects nothing more. This proves the claim for \(i+1\) and the assertion for these \(r\) rows.

After the block requests, \(h(a_0)=\tau_0\) and \(h(a_i)=\tau_i\) for \(i\ge1\), and every key of \(B_i\) has height at most \(\tau_i\). The request to \(a_{r-1}\) touches that key alone, since it already has maximum height. Write \(\sigma_i\) for the time of the request to \(a_i\). For \(i<r-1\), just before \(\sigma_i\) no key of \(B_i\) is higher than \(a_i\), and \(a_{i+1}\) has the newest timestamp \(\sigma_{i+1}\). The right scan therefore selects only \(a_{i+1}\). For \(i\ge1\) every key to the left of \(a_i\) has height at most \(\tau_{i-1}<h(a_i)\), so the left scan selects nothing. At the end of the lap \(h(a_0)=\sigma_0\) and \(h(a_i)=\sigma_{i-1}\) for \(i\ge1\). These heights weakly decrease with \(i\) and exceed all the \(\tau\)'s, restoring strict readiness. There were \(2(r-1)+1\) pivot touches on the first \(r\) rows and \(1+2(r-1)\) on the remaining rows.

\emph{Reversed lap.} By readiness no key is higher than \(a_0\), so its request touches it alone. Let \(\alpha_i\) be the time of the request at \(a_i\). For \(i\ge1\), just before \(\alpha_i\) the pivot \(a_{i-1}\) has the newest timestamp and nothing to the right of it has changed. The scan to the left from \(a_i\) passes the keys of \(B_{i-1}\), none of them higher than \(a_i\), and selects \(a_{i-1}\). By readiness the scan to the right selects nothing. After these \(r\) rows \(h(a_i)=\alpha_{i+1}\) for \(i<r-1\) and \(h(a_{r-1})=\alpha_{r-1}\). Every pivot is now strictly higher than every key that is not a pivot.

Let \(\rho_i\) be the time of the request in \(B_i\), so that \(\rho_{r-1}<\cdots<\rho_0\). We claim that just before \(\rho_i\) nothing to the left of \(a_{i+1}\) has changed since the pivot requests, and that \(a_{i+1}\) has the newest timestamp if \(i<r-1\). For \(i=r-1\) nothing has changed at all. The scan to the left leaves \(B_i\) below the height of \(a_i\) and selects it. Farther left it meets keys that are not pivots, which are lower than \(a_i\), and the pivots \(a_j\) with \(j<i\). For \(i<r-1\) these have heights \(\alpha_{j+1}\le\alpha_i<\alpha_{i+1}=h(a_i)\). For \(i=r-1\) the pivot \(a_{r-2}\) ties with \(a_{r-1}\) and the others are lower. In both cases the scan selects nothing more. If \(i<r-1\), the scan to the right selects \(a_{i+1}\), and nothing is higher than \(a_{i+1}\). This proves the claim for \(i-1\) and the assertion for these rows. At the end \(h(a_0)=\rho_0\) and \(h(a_i)=\rho_{i-1}\) for \(i\ge1\), while the keys of \(B_i\) have height at most \(\rho_i\). The profile is pivot-ready, and the pivots were again touched \(1+2(r-1)\) and \(2(r-1)+1\) times.
\end{proof}

In the situation of Lemma~\ref{lem:laps} the keys of \(B_i\) are touched only by the requests in \(B_i\). For the laps of \(W_{r,d}\) and of its reversal these requests lie in \(I_i\). The scan from a key of \(I_i\) meets the keys of \(I_i\) before all others. The touched keys of \(I_i\) are therefore those of the Greedy row of \(I_i\) regarded as a universe by itself. The next lemma controls the spacers of the block.

\begin{lemma}[Spacers of a block]\label{lem:blockspacers}
Suppose that from some time on the keys of \(B_i\) are touched only on rows that request keys of \(I_i\). If then or later \(h(\ell_i)\le h(\min I_i)\), the spacer \(\ell_i\) is never touched afterward. The first inequality holds after any request to \(\min I_i\). For \(i<r-1\), if \(h(c_i),h(d_i)\le h(\max I_i)\), neither right spacer is touched afterward. Both inequalities hold after any request to \(\max I_i\).
\end{lemma}
\begin{proof}
A scan from a key of \(I_i\) reaches \(\ell_i\) only after passing \(\min I_i\) or starting there, so with threshold at least \(h(\min I_i)\). It selects \(\ell_i\) only if \(\ell_i\) is strictly higher. Hence the inequality \(h(\ell_i)\le h(\min I_i)\) persists once it holds, because the height of \(\min I_i\) never decreases. A row requesting \(\min I_i\) gives it the newest timestamp, so the inequality holds after that row. For \(i<r-1\), the argument for \(c_i,d_i\) and \(\max I_i\) is symmetric. A scan reaches \(d_i\) after \(c_i\), with a threshold that is still at least \(h(\max I_i)\).
\end{proof}

Both extreme keys of \(I_i\) are requested in \(W_{r,d}\). At depth one they equal \(b_i\). At greater depth the least key of \(I_i\) is the first pivot of the copy on \(I_i\), and its greatest key is the greatest key of the last interval of that copy.

\paragraph{A second initial tree.}
Define a BST \(T^{\circ}_{r,d}\) on the keys of \(T_{r,d}\) recursively. For \(d=0\) it is the single key. For \(d\ge1\), put the pivots on an increasing right spine with root \(a_0\). Hang a copy of \(T^{\circ}_{r,d-1}\) on \(I_i\) as the left child of \(a_{i+1}\) for \(i<r-1\), and hang the copy on \(I_{r-1}\) as the right child of \(a_{r-1}\). For each \(i\), attach \(\ell_i\) as the left child of \(\min I_i\). For \(i<r-1\), also attach \(c_i\) as the right child of \(\max I_i\) and \(d_i\) as the right child of \(c_i\). These positions are free, since \(\min I_i\) and \(\max I_i\) are the extreme keys of the subtree on \(I_i\).

\begin{proposition}\label{prop:secondtree}
Fix \(r\ge2\) and \(d\ge0\). For either \(V=W_{r,d}\) or \(V=\rev(W_{r,d})\), and every integer \(s\ge1\),
\[
      G_{T^{\circ}_{r,d}}(V^s)=s\,m_dc_d=\OPT(V^s).
\]
Greedy touches no spacer in either execution. In particular, on the forward word \(W_{r,d}^{s}\), the initial trees \(T_{r,d}\) and \(T^{\circ}_{r,d}\) give Greedy costs in the ratio \(g_d/c_d\) for every \(s\).
\end{proposition}
\begin{proof}
We induct on \(d\) for both reading directions. At depth zero each request touches the single key. Suppose \(d\ge1\). The pivot \(a_i\) has depth \(i\), and the keys of each block lie below its bounding pivots. This also holds in the last block, which has only one bounding pivot. The initial profile is therefore strictly pivot-ready. Lemma~\ref{lem:laps} preserves strict readiness on every forward lap. The same initial profile satisfies the weak inequalities needed for a reversed lap, and each reversed lap preserves them. In either direction a lap contributes exactly \(4r-2\) pivot touches, and only a request in \(I_i\) touches a key of \(B_i\).

Initially \(h(\ell_i)<h(\min I_i)\) for every \(i\), and \(h(d_i)<h(c_i)<h(\max I_i)\) for \(i<r-1\). By Lemma~\ref{lem:blockspacers} the outer spacers are never touched. Inside \(I_i\) the initial depths differ from those in \(T^\circ_{r,d-1}\) by the same shift, and each visit gives the isolated Greedy row. The child receives \(W_{r,d-1}^{s}\) on the forward reading and \(\rev(W_{r,d-1})^{s}\) on the reverse reading. Interleaving visits to different children preserves each child's timestamp order. The induction hypothesis therefore gives \(s m_{d-1}c_{d-1}\) touches in each child, none on its spacers. Adding the contributions from the \(s m_{d-1}\) laps and the \(r\) children gives
\[
   G_{T^{\circ}_{r,d}}(V^s)
     =s m_{d-1}(4r-2)+r s m_{d-1}c_{d-1}
     =s m_dc_d
\]
by~\eqref{eq:rec}. Theorem~\ref{thm:main} gives this exact optimum for the forward word. Reversing the time rows of a satisfied completion preserves its size and satisfaction. Since \(\rev(W_{r,d})^s=\rev(W_{r,d}^s)\), the freely initialized optimum has the same value for the reversed word.
\end{proof}

On the depth-one forward word, Greedy from \(T_{r,1}\) touches each requested key only on its own request. The remaining \(8r-6\) touches per period are all on spacers. From \(T^{\circ}_{r,1}\) no spacer is touched, and the \(3r-2\) touches beyond the requests themselves all go to pivots.

\paragraph{The word \(R_d\).}
Let \(R_0\) be empty. For \(d\ge1\) the word \(R_d\) has two phases. The first consists of the two doubled passes of Lemma~\ref{lem:prepare} on the pivots \(a_0,\ldots,a_{r-1}\). The second consists of \(|R_{d-1}|\) forward laps. Lap \(j\) delivers the \(j\)-th letter of \(R_{d-1}\) to each of \(I_0,\ldots,I_{r-1}\) and then requests \(a_{r-1},\ldots,a_0\). This is the prefix \(P_d\) of Section~\ref{sec:force} with the pivots in place of the spacers. Every letter of \(R_d\) is a pivot at some level, hence a key requested in \(W_{r,d}\), and
\[
 |R_d|=4r+2r|R_{d-1}|=\frac{4r}{2r-1}\bigl((2r)^d-1\bigr)<3m_d .
\]

\begin{theorem}\label{thm:relax}
Let \(r\ge2\) and \(d\ge0\), and let \(V\) be \(W_{r,d}\) or its reversal. Start from any finite height profile and serve \(R_d\) followed by copies of \(V\). In every copy of \(V\) the requested keys receive exactly \(m_dc_d\) touches, and no spacer is touched after the first copy. In particular, after \(R_dV\) every further copy of \(V\) costs Greedy exactly \(m_dc_d\).
\end{theorem}
\begin{proof}
Induct on \(d\). For \(d=0\) each request touches the only key once. Let \(d\ge1\). By Lemma~\ref{lem:prepare}, after the first phase the pivot heights strictly decrease from left to right, and every pivot is strictly higher than all keys of the blocks it bounds. The profile is strictly pivot-ready. The second phase consists of forward laps and ends strictly pivot-ready by Lemma~\ref{lem:laps}. If \(V=W_{r,d}\), its forward laps preserve strict readiness. If \(V=\rev(W_{r,d})\), its reversed laps start from that same profile and preserve weak readiness. In all cases every lap touches pivots \(4r-2\) times, and the keys of \(I_i\) are touched only on visits to \(I_i\), where they form the isolated Greedy row of \(I_i\).

The trace on \(I_i\) is thus the isolated Greedy trace of the letters it receives, namely \(R_{d-1}\) followed by copies of \(W_{r,d-1}\) or of its reversal. It starts from the finite profile left on \(I_i\) by the first phase. By the induction hypothesis, in each of these copies the requested keys of \(I_i\) receive exactly \(m_{d-1}c_{d-1}\) touches, and no spacer inside \(I_i\) is touched after the first. One copy of \(V\) consists of \(m_{d-1}\) laps and contains one such copy in every interval. Its requested keys therefore receive
\[
      m_{d-1}(4r-2)+r\,m_{d-1}c_{d-1}=m_dc_d
\]
touches by~\eqref{eq:rec}. The first copy of \(V\) requests \(\min I_i\) and \(\max I_i\) for every \(i\). By Lemma~\ref{lem:blockspacers} no outer spacer is touched after it.
\end{proof}

For an example of a first copy that touches a spacer, take \(r=2,d=1\). Number the eight keys from one and start from the increasing right spine. Here \(R_1=(6,6,1,1,6,6,1,1)\) and \(W_{2,1}=(3,8,6,1)\). The first copy after \(R_1\) has row costs \(3,3,1,2\). On the second copy they are \(3,2,1,2\). The difference is a touch to spacer \(7\) on the first request to \(8\). Hence the first copy costs nine and every later copy costs eight. The spacer preparation \(P_1\) gives fourteen touches per forward period.

Sadeh and Kaplan delete the middle block of \(PQZ^k\) to obtain \(PZ^k\) and use a reversed prefix for their reversal bound \cite[proofs of Theorems~6 and~7]{SK}. Their preparations lead to two different static trees on \(Z\). We use their deletion and reversed-prefix arguments. The larger factor comes from the two costs proved here for the recursive word \(W_{r,d}\).

\begin{proof}[Proof of Theorem~\ref{thm:delrev}]
Take \(R=R_d\) and \(P=P_d\), and fix an initial BST \(T\). Every row costs at most \(n\). By Theorem~\ref{thm:main}, the \(s+1\) copies of \(W\) that follow \(P\) cost exactly \((s+1)mg_d\). This gives the lower bounds on \(G_T(X')\) and on \(G_T(\rev(Y))\), since \(\rev(Y)=PW^{s+1}\rev(R)\). In \(X\), the rows of \(P\), of \(R\), and of the first copy of \(W\) number fewer than \(6m+3m+m\). By Theorem~\ref{thm:relax}, applied to the profile reached after \(P\), the remaining \(s\) copies cost exactly \(s\,mc_d\). In \(Y\), the rows of \(R\), of the first copy of \(\rev(W)\), and of \(\rev(P)\) again number fewer than \(10m\), and the remaining \(s\) copies of \(\rev(W)\) cost exactly \(s\,mc_d\).
\end{proof}

\paragraph{The optimum under deletion and reversal.}
For the freely initialized optimum, arboral satisfaction is symmetric under reversing the order of the rows, so \(\OPT(\rev(X))=\OPT(X)\). If \(X'\) is a nonempty subsequence of \(X\), merge every deleted row of a satisfied completion of \(X\) into a kept row by a nondecreasing map. Lemma~\ref{lem:project} gives a satisfied completion of \(X'\), so \(\OPT(X')\le\OPT(X)\). In particular \(\OPT(X)\ge\OPT(W^{s+1})=(s+1)mc_d\) for the word \(X\) of Theorem~\ref{thm:delrev}, and likewise for \(Y\). Greedy is thus within \(10mn\) of the optimum on \(X\) and on \(Y\). On \(X'\) and on \(\rev(Y)\) it pays at least \((s+1)mg_d\), while their optimum is at most \((s+1)mc_d+10mn\).

Theorem~\ref{thm:delrev} involves only costs of Greedy. By Appendix~\ref{app:equiv} these are the search-path costs of GreedyFuture from \(T\), so both parts hold verbatim in the setting of \cite[Theorems~6 and~7]{SK}.

\section{How far can the substitution go?}\label{sec:ceiling}
The coefficient \(9/4\) is sharp for substitutions of this outer sweep. The arity \(r\) may vary through the recursion, and any subset of the \(b_i\)'s may be expanded. On a lap with \(e\le r\) expanded leaves, removing the visits charged to the children leaves the outer contributions
\[
        G'=10r-6-e,\qquad C'=5r-2-e,\qquad
        4G'-9C'=5e-5r-6<0 .
\]
Take a common period in which every local word completes a whole number of copies. By Lemmas~\ref{lem:greedycomp} and~\ref{lem:optcomp}, each exact cost is the sum of the contributions from all laps at all nodes. A one-key terminal contributes equally to both costs. With the specified starts, every finite construction of this form therefore has ratio strictly below \(9/4\). Theorem~\ref{thm:main} approaches this supremum.

More generally, suppose a period of \(m\) requests has Greedy cost \(G\), optimal cost \(C\), and \(L<m\) visits to leaves satisfying the two substitution lemmas. Assume these costs repeat exactly for every number of laps with the specified Greedy start and a returning optimal comparator. Give each eligible leaf a depth-\((d-1)\) copy of this same construction. If a leaf occurs \(u\) times per lap, it serves \(u\) whole child periods in \(m_{d-1}\) laps. Therefore the new mean Greedy cost is \((G-L)/m+(L/m)g_{d-1}\), and the optimal mean satisfies the same recurrence with \(C,c_{d-1}\). Since \(L/m<1\), the limiting ratio is
\[
                    \frac{G-L}{C-L}.
\]
Under the two substitution lemmas and the exact repetition hypotheses, an outer period gives a limiting ratio above \(9/4\) exactly when \(4G-9C+5L>0\). At \emph{every} arity the full sweep gives
\[
             4(10r-6)-9(5r-2)+5r=-6 .
\]

Can a different staggered walk, with a legal Greedy start and a returning optimal comparator, have enough eligible leaf visits to make this expression positive? Proposition~\ref{prop:stagger} bounds its unsubstituted ratio by two. To see what that says about substitution, write \(m\) for its length, \(H\) for its moves, \(T=(m-H)/2\) for its pairs of turns, and \(e\) for the moves entering an extreme cell. Turns alternate between the two directions and hence pair up over a period. Write \(\bar G,\bar C\) for the limiting costs per period. For walks visiting at least two cells the proposition gives
\[
  4\bar G-9\bar C+5L
   \ \le\ 4\bigl(5H+3(m-H)-e\bigr)-9(H+3m/2)+5L
   \ =\ 5(L-m/2)+2T-4e .
\]
Two consecutive ranks in the active-key comparator of Lemma~\ref{lem:optcomp} cannot both be leaves. Their lowest common ancestor has rank between them and must be one of the two. Thus at most one of \(a_i,b_i\) in any visited cell is eligible. The two keys occur equally often. If \(h_i\) counts moves from cell \(i\) to \(i+1\), there are \(h_i\) reverse crossings of the same boundary. If \(t_i\) counts turns \(b_i\to a_i\), the departures from \(b_i\) and the arrivals at \(a_i\) both number \(h_i+t_i\). The count also holds at the rightmost cell, where \(h_i=0\). It follows that \(L\le m/2\), giving an upper bound of \(2T-4e\). Already at \(e=2\) and \(T=5\) this bound is \(2\). Whether a general staggered walk can make the expression positive remains open.

For Splay, Levy gives a lower bound of two \cite[Section~2.5]{Levy}, also recorded by Sadeh and Kaplan \cite[p.~53:3]{SK}. Can Splay have a recurrent ratio strictly above two against the root-connected optimum of Section~\ref{sec:model}?

\appendix
\section{Exact geometric correspondences}\label{app:equiv}
The correspondence of Demaine, Harmon, Iacono, Kane, and P\u{a}tra\c{s}cu \cite{DHIKP} gives two cost identities in our model. The offline identity allows a free choice of initial tree. The identity for Greedy holds for each prescribed initial tree.

\subsection{Satisfied sets and freely initialized optimum}
\begin{proposition}
For any word \(X\), the minimum number of points in a satisfied completion of its requests equals the minimum cost of a freely initialized BST with root-connected actions.
\end{proposition}
\begin{proof}
First consider the points touched by an actual execution. Suppose points in columns \(u<v\) and rows \(i<j\), respectively, span a rectangle with no third point. On row \(i\) the touched set contains \(u\) and no key in \((u,v]\). In the after-tree \(v\) thus lies in the untouched fringe gap whose lower boundary is \(u\). The boundary \(u\) is an ancestor of every key in that gap. Indeed, in the BST on the touched keys the search for that external gap visits its predecessor \(u\). No intermediate row touches \(u\), so the subtree rooted there can move as a whole but stays intact. In particular \(u\) stays an ancestor of \(v\). Touching \(v\) on row \(j\) must then touch \(u\), a contradiction. Reflection treats the opposite spatial orientation. Thus each execution gives a satisfied completion, with exactly its cost in points.

Conversely, take a satisfied completion \(P\) and let \(R_t\) be the set of keys on row \(t\). Each \(R_t\) contains its request. We use the min-Cartesian tree on keys with distinct priorities. The key of least priority is the root, and the same rule determines the two subtrees on either side. Just before row \(t\), assign each key the priority
\[
  \big(\text{next row in \(P\) at or after \(t\)},\
        -\text{last row in \(P\) before \(t\)},\
        \text{key}\big)
\]
in lexicographic order. Use \(+\infty\) for a missing next row and \(0\) for a missing last row. Choose the initial Cartesian tree freely. All of \(R_t\) has first coordinate \(t\), strictly earlier than every other key, so \(R_t\) is root-connected and may be touched.

To pass to the priorities for \(t+1\), it suffices to rearrange \(R_t\) and reattach its ordered fringe. Consider a gap between consecutive keys of the touched set, or an extreme gap with a single boundary. Let \(j\) be the first later row containing a key strictly inside the gap. If \(j\) exists, it must contain every boundary of the gap. For the left boundary, take its last point before \(j\), which lies on or after \(t\), and the leftmost gap point on row \(j\). The rectangle between them has no third point unless row \(j\) contains the left boundary. The rightmost gap point gives the same argument for the right boundary.

After row \(t\) the next touch of a boundary comes no later than the next touch of any interior key. This also holds when the gap has no future touch. In a tie the boundary has priority, since its last touch is now \(t\). The priorities inside the gap have stayed fixed. Build the Cartesian tree on \(R_t\) with the new priorities and hang each old gap subtree in its inorder slot. Heap order holds within each part and across the attachment edge, whose parent is a boundary. By uniqueness this is the Cartesian tree for \(t+1\). These actions are legal and cost exactly \(\sum_t|R_t|=|P|\).
\end{proof}

\subsection{Geometric Greedy and the search path of GreedyFuture}
GreedyFuture searches the current tree and rearranges only the search path. In the treap specification of Sadeh and Kaplan \cite[Algorithm~1]{SK}, let its path vertices in key order be \(v_1<\cdots<v_j\) and add sentinels \(v_0=-\infty,\ v_{j+1}=+\infty\). The new path skeleton is a min-Cartesian tree. The priority of \(v_i\) is the time of the first later request in \((v_{i-1},v_{i+1})\), with \(+\infty\) if absent. Equal priorities may be resolved arbitrarily. The fringe is reattached in order.

\begin{proposition}
Starting from \(T\), the search path of GreedyFuture on each row equals the geometric Greedy touch set from heights \(-\mathrm{depth}_T\). This holds for any permissible resolution of ties. In particular their exact distinct-node costs agree for every finite word.
\end{proposition}
\begin{proof}
Compute the geometric rows, and just before time \(t\) let \(\nu_t(v)\) be the next geometric touch time of \(v\), including \(t\) itself, or \(+\infty\) if none. Define a Cartesian order giving precedence first to higher old heights and then to smaller \(\nu_t(v)\). Remaining ties may be resolved by any strict ordering. In a Cartesian tree the key of minimum priority in an interval is the lowest common ancestor of its endpoints (see Lewenstein's survey \cite[Section~3]{MLrange}). Thus \(z\) is an ancestor of the request \(x\) exactly when \(z\) has first priority in the inclusive key interval between them. If \(z\) is a geometric touch, it is \(x\) or the unique height maximum there. Conversely, an untouched \(z\) either loses to a higher key or ties for the maximum with a nearer key. In the second case the first key attaining this maximum in the scan from \(x\) is touched now, so it beats \(z\) by the next-touch rule. This proves the path identity for every choice of tertiary order. Initially every interval has a unique shallowest key in \(T\), namely the lowest common ancestor of its endpoints. Hence the initial Cartesian tree is \(T\).

After the row, precisely its path vertices reach the new global maximum height. The priorities among all other keys can be kept unchanged, so their fringe subtrees stay intact. All path keys now tie in height. We claim the next geometric touch of \(v_i\) is the first later genuine request in \((v_{i-1},v_{i+1})\). On each existing side the neighboring path vertex has just tied \(v_i\), and all intervening keys have smaller heights. Requests from outside the open interval cannot pass a neighboring vertex to reach an intervening key or \(v_i\), since the neighbor's height can only increase. The same is true of a request at the neighbor itself. At the first request in the interval, either \(v_i\) is requested or it is the unique height maximum from the request to \(v_i\). This proves the claim, including the extreme and infinite cases. The order on the path is exactly the GreedyFuture priority order. Its permissible tie choices can be used as the new tertiary order on the path, independently of the retained fringe orders. Induction proves the assertion.
\end{proof}

\section{Staggered walks have limiting ratio at most two}\label{app:single}
Retain the active order \(a_0<b_0<\cdots<a_{r-1}<b_{r-1}\). A \emph{staggered walk} is a cyclic word with the following permitted transitions. From \(b_i\) it goes to \(b_{i+1}\) or \(a_i\), and from \(a_i\) it goes to \(a_{i-1}\) or \(b_i\), using only existing keys. Call a change of cell a \emph{move} and a change of key within a cell a \emph{turn}. There may be any finite number of unrequested stored keys between or beyond the requested keys.

\begin{proposition}\label{prop:stagger}
Suppose a staggered period \(W\) of length \(m\) visits at least two cells. Let \(H\) count the moves and let \(e\) count the moves entering the lowest or highest visited cell. For every initial BST \(T\),
\[
 \limsup_{s\to\infty}\frac{G_T(W^s)}s\le5H+3(m-H)-e,\qquad
 \liminf_{s\to\infty}\frac{\OPT(W^s)}s\ge H+\tfrac32m .
\]
Consequently \(\limsup_{s\to\infty}(G_T(W^s)-2\OPT(W^s))/s\le-e\le-2\). For a walk in one cell the excess is also at most \(-2\). The supremum of the limiting ratios over staggered walks, layouts, and starts is two.
\end{proposition}
\begin{proof}
To travel from the lowest visited cell to the highest, the walk must cross each intervening boundary to the right on the \(b\)'s. The return crossings use the \(a\)'s. Hence the visited cells are consecutive, both keys in each are requested, and \(e\ge2\).

Repeat the walk indefinitely. Suppose a row touches three or more keys between two consecutive active keys, endpoints included. A middle touch is unrequested and now has the same height as the touches on either side. Every later scan starts at a boundary or outside the interval. The nearer bounding touch shields the middle key permanently. Each such row therefore accounts for a distinct key's last touch, so there are finitely many. Once both extreme active keys have been requested, they also shield all exterior keys.

Consider a move from \(b_{i-1}\) to \(b_i\) after this finite initial part. The preceding request blocks the left scan. If cell \(i+1\) is visited, all requests since the most recent \(a_{i+1}\) have been to its left. Returning to cell \(i\) from any key to its right would have required passing through \(a_{i+1}\) again. Thus \(a_{i+1}\) still shields everything to its right. The row is confined to
\[
     [b_{i-1},a_i]\ \cup\ [a_i,b_i]\ \cup\ [b_i,a_{i+1}],
\]
with the last interval omitted at the highest cell. Each interval contributes at most two hits, and \(b_i\) is counted twice when the last interval is present. Hence a move costs at most five, or four on entering the highest cell. For a turn from \(a_i\) to \(b_i\) only the last two intervals can contribute, so the cost is at most three. Reflection gives the bounds for rows at \(a_i\), including the saving on entry to the lowest cell. Summing proves the Greedy inequality.

For the offline bound, cut the period between \(a_\ell\) and the following \(b_\ell\), where \(\ell\) is the lowest visited cell. Such a transition occurs because \(a_\ell\) cannot move farther left. Thus \(s\) copies start at \(b_\ell\) and end at \(a_\ell\). Take a minimum satisfied completion on the active keys. Peel the highest remaining cell \(j>\ell\). Each excursion into it consists of \(v\ge1\) consecutive pairs \(b_j,a_j\), preceded by a row at \(b_{j-1}\) and followed by a row at \(a_{j-1}\). The bottom cut ensures both boundary rows are present, and different excursions have distinct boundary rows.

Delete the two columns of cell \(j\). On each of the \(v\) disjoint row pairs we lose at least three points, by the consecutive-row assertion of Lemma~\ref{lem:project}. Merge the first excursion row into its predecessor and all the remaining excursion rows into its successor. This is a nondecreasing contraction of time. At the incoming boundary a shared column on the two adjacent rows gives an additional lost point. If the column was deleted, use the point on the predecessor. If it survived, use the duplicate lost in the merger. The last excursion row and its successor give one more lost point by the same argument. These losses are distinct from one another and from the \(3v\) losses on the deleted columns of the excursion rows.

The projection is a satisfied completion on the remaining cells. Each excision turns the two boundary moves into a permitted turn \(b_{j-1}\to a_{j-1}\), leaving every lower move intact. The cut is preserved. Thus peeling accounts for \(3/2\) points per removed request and one point per removed move. In the last cell the word consists of consecutive pairs \(b_\ell,a_\ell\), each requiring at least three points. The cost is at least \(s(3m/2+H)\) at this cut. At any other cut, restrict to \(s-1\) full copies at the chosen cut and take the limit inferior. Subtracting twice this lower bound from the Greedy inequality gives the claimed excess.

Both costs have limiting means per period. Greedy's boundary height order has finitely many possible values and a deterministic successor, so it is eventually periodic. For the optimum, fix \(u\) and restrict to disjoint blocks of \(u\) periods to obtain \(\liminf_s\OPT(W^s)/s\ge\OPT(W^u)/u\). The supremum over \(u\) therefore bounds the limit inferior below and every term above, proving convergence.

A one-cell word alternates between its two keys. In the recurrent execution every row has at most two touches, while each pair requires at least three offline points. Its excess per period is at most \(-m\le-2\). Finally, on \(W_r\) of~\eqref{eq:sweep} we have \(H=2r-2\), \(m=2r\), and \(e=2\). The Greedy upper bound is \(10r-6\) and the offline lower bound is \(5r-2\). Lemma~\ref{lem:sweeprows} and~\eqref{eq:outeropt} attain both. Their ratio tends to two as \(r\) grows.
\end{proof}

\section{Greedy costs for the two monotone parts of a bitonic word}\label{app:layouts}
The limiting offline cost of a bitonic word depends only on its number of ranks. For the spacer layouts below, Greedy's cost also depends on which intermediate ranks lie on the ascent. Give each rank on the increasing part the label \(U\) and each rank on the decreasing part the label \(D\). Assign the minimum \(0\) to \(D\) and the maximum \(k-1\) to \(U\). Let \(p\) count consecutive ranks in key order with labels \(UD\).

\begin{proposition}\label{prop:bitlayout}
Store one spacer in each open gap \(J_i=(i,i+1)\), and a second spacer in every \(UD\) gap. There is a legal initial BST such that, after one preparation request at \(0\), the bitonic word cut just after \(0\) costs exactly \(4(k-1)+2p\) Greedy touches per period, including the first. The largest cost of this construction over all assignments of the two labels is \(2Q_k-2\).
\end{proposition}
\begin{proof}
Put the spacers on an increasing right spine and the active ranks at its external leaves. Call the maximum height of the spacers in \(J_i\) its \emph{gap height} \(H_i\). Each active rank begins strictly below each adjacent gap height. The preparation at \(0\) touches just \(0\) and its sole neighboring spacer, since \(J_0\) is a single-spacer gap and all farther spacers are lower. Thus \(H_0\) is the newest time and the \(H_i\) decrease strictly with \(i\).

An increasing step from the preceding request \(a\) to the new request \(x>a\) hits the gaps \(J_a,\ldots,J_{x-1}\), as well as \(J_x\) if \(x<k-1\). It touches just one active rank, \(x\). The corresponding rule for a decreasing step follows by reflection.

At the start of the first ascent, the gap heights strictly decrease. For later ascents we use a weaker condition. The \(H_i\) weakly decrease with \(i\), with a strict inequality \(H_{j-1}>H_j\) at each interior \(D\)-rank \(j\). The gap \(J_0\) has the newest timestamp. No active key exceeds an adjacent gap height, and every upcoming \(U\)-rank is strictly below each adjacent gap height.

Consider an increasing step \(a\to x\). By induction over the steps, \(J_a\) has the preceding row time, and all gaps strictly to its right are untouched in this half. All ranks strictly between \(a\) and \(x\) have label \(D\). Thus the gap heights strictly increase in the left scan from \(J_{x-1}\) to \(J_a\), ending at a global maximum. In the right scan, \(H_x\), when it exists, dominates the rest of the tail. The strict adjacent inequalities for \(x\) still hold, since it has not been touched in this half and gap heights only increase. The scan threshold after a whole gap is at least that gap's maximum, so no other active key can be selected. The claimed gaps and only those gaps have a selected spacer. On updating the row, both available adjacent gaps of \(x\) are renewed together with \(x\). This preserves the weak protection of all active keys.

By the end of the ascent every gap was crossed. The optional forward hit at its left endpoint, if any, precedes that crossing, so its last touch was at the first \(U\)-rank strictly to its right. These final heights weakly increase with spatial rank, stepping strictly up just after each interior \(U\)-rank (from \(J_{j-1}\) to \(J_j\)). Every \(D\)-rank, including \(0\), is now strictly below its adjacent gap heights. This is precisely the reflected start condition for the descent, with the peak at the newest time. Reflecting the argument proves the decreasing rule and restores the start condition for the next ascent. Equivalently, at its bottom boundary \(H_i\) is the time of the last descending visit to the greatest \(D\)-rank at most \(i\).

Fix a doubled gap \(J_i\). In time order, its four visits are the increasing request at \(i\), the next increasing request beyond \(i+1\), the decreasing request at \(i+1\), and the next decreasing request below \(i\). Denote its spacers by \(z_L<z_R\). At the increasing endpoint, \(z_L\) is at least as high as \(z_R\). This holds initially by the spine order and later because the last decreasing crossing raised both spacers together. Thus the endpoint request touches only \(z_L\).

The next crossing scans from the right. Its threshold is at most \(H_{i+1}\) when it reaches \(J_i\), since the intervening gap heights are at most \(H_{i+1}\) and the active ranks are protected. On the first ascent the spine order puts this threshold below the initial height of \(z_R\). On later ascents \(H_{i+1}\) still equals the time of the previous decreasing visit to \(i+1\). The decreasing crossing that renewed \(z_R\) came later. The scan therefore takes \(z_R\) and then the more recently touched \(z_L\), and gives both spacers the same new height. The decreasing endpoint now touches only \(z_R\). On the decreasing crossing, the gaps to the left have height at most the time of the increasing visit to \(i\). That visit preceded the increasing crossing that renewed \(z_L\), so the reflected scan touches both spacers. This accounts for all four visits from the first period onward.

Count the \(k\) request touches and one touch per hit gap. Each of the \(k-1\) gaps is crossed once in each direction. There is one additional forward gap on each of the \(k-2\) rows with a nonextreme request, giving \(k+2(k-1)+(k-2)=4(k-1)\) touches so far. Each doubled gap adds one touch on each of its two crossings. The \(UD\) pairs are disjoint and use only the \(k-2\) intermediate ranks, so \(p\le\lfloor(k-2)/2\rfloor\). Labelling successive interior pairs \(UD\) attains equality and gives the maximum cost \(2Q_k-2\).
\end{proof}

\begin{proposition}[Minimum size for a sweep with bitonic children]\label{prop:familyminimum}
Consider one outer sweep of arbitrary arity, with a child from Proposition~\ref{prop:bitlayout} at each expanded leaf and the Greedy starts specified there. A limiting ratio greater than two requires at least 47 stored keys and at least 21 requested keys. Both minima are attained together. At 47 stored keys, the only multiset of child parameters \((j,p)\) attaining a ratio greater than two is \(\{(3,0),(4,1),(5,1),(5,1)\}\), where \(j\) counts active ranks and \(p\) counts doubled gaps. Four four-rank children with one doubled gap each attain ratio two on 46 stored and 20 requested keys.
\end{proposition}
\begin{proof}
A child with \(j\ge2\) active ranks and \(p\) doubled gaps uses \(2j-1+p\) stored keys. Define its two contributions by
\[
 w=2j+3+p,\qquad v=1-\frac{2(\lfloor j/2\rfloor-p)}{j}.
\]
An unexpanded leaf is the singleton case \(j=1\), with \(w=5\) and \(v=0\). If the child parameters vary, the total storage is \(n=\sum w-2\) and the number of distinct requests is \(K=\sum(j+1)\). The limiting excess of Greedy over twice the optimum per outer lap is \(\sum v-2\). Indeed, the outer contribution to the excess is \(r-2\) after subtracting one common touch at each of the \(r\) leaves. A child supplies its own mean excess \((4(j-1)+2p-2Q_j)/j=v-1\), by Theorem~\ref{thm:bitonic} and Proposition~\ref{prop:bitlayout}. A singleton supplies \(-1\). This computation also applies at cuts where the bitonic optimum is attained only in the limit.

Since \(p\le\lfloor j/2\rfloor-1\), we have \(v\le 1-2/j\le(j+1)/10\) for \(j\ge2\). The second inequality is \((j-4)(j-5)\ge0\) for integral \(j\). The singleton satisfies the same bound \(v\le(j+1)/10\). Thus \(\sum v>2\) requires \(K\ge21\), for every arity and every child size.

It remains to classify the possibilities with \(n\le47\). Set \(D=3w-70v\) for each child. Then \(\sum w\le49\), and \(\sum v>2\) requires \(\sum D<7\). All individual \(D\)'s are nonnegative. To see this, a child fitting the budget has \(j\le23\), and increasing \(p\) by one decreases \(D\) by \(140/j-3>0\). At maximum \(p\), the values of \(D\) for \(j=2,3,4,5,6,7\) are
\[
                21,\quad 11/3,\quad 1,\quad 0,\quad 13/3,\quad 7.
\]
From \(j=5\) onward the minimum increases at every step. The weight \(w\) increases by at least two, while \(v=1-2/j\) increases by \(2/(j(j+1))\). A singleton has \(D=15\). Only \(j=3,4,5,6\) remain possible, each at maximum \(p\), since removing one doubled gap would increase \(D\) by more than seven. The possible \((w,v)\) pairs are
\[
                (9,1/3),\quad(12,1/2),\quad(14,3/5),\quad(17,2/3).
\]

Three or fewer children give \(\sum v\le2\), and six or more require weight at least 54. With five children the budget permits at most one child of weight 12 and all others have weight 9, giving \(\sum v\le11/6\). With four children, one of weight 17 leaves at most 32 for the other three. At least two of those three have weight 9 and the remaining child has weight at most 14, so \(\sum v\le 2/3+2/3+3/5<2\).

It follows that there are four children, all of sizes in \(\{3,4,5\}\). If \(u\) children have size three and \(z\) have size five, the weight bound gives \(48-3u+2z\le49\) and positive excess requires \(2-u/6+z/10>2\). Together with \(u+z\le4\) these force \((u,z)=(1,2)\). The unique multiset of child parameters at minimum storage is \((3,0),(4,1),(5,1),(5,1)\), realized in Proposition~\ref{prop:compact}. Four maximal four-rank children give \(G=176\) and \(\OPT=88\) per 32 requests on 46 stored and 20 requested keys.

\end{proof}

\section{Certificates for the small-instance bounds}\label{app:finite}
The equalities in Table~\ref{tab:small} follow from finite upper-bound certificates and periodic witnesses. The \(9/4\) construction and Proposition~\ref{prop:compact} have direct proofs. The supplement contains the enumerators, integer verifiers, witnesses, and output logs.

\paragraph{The finite graph.}
Fix the stored order and the allowed requests. For each allowed request \(x\), the Greedy state stores a bit mask of the columns touched by a search at \(x\). Call \(x\) a viewer of \(y\) if its mask contains \(y\). The viewers of \(y\) are the allowed keys strictly between its nearest other columns of height at least \(h(y)\) on either side. Missing boundaries are at infinity. If the row leaves \(y\) untouched, its request lies outside this open interval. The boundary blocks the scan and both blockers persist, so \(y\) keeps its viewers. If the row touches \(y\), its height is the newest timestamp and its blockers are the nearest other touches on that row. These rules determine the successor masks.

Pair this state with an arbitrary comparator BST. Enumerate a comparator action by its touched set \(D\), containing the request and closed under taking ancestors in the before-tree. The after-tree ranges over all trees for which \(D\) is ancestor-closed and the ordered fringe is identical. This enumerates exactly the legal actions of Section~\ref{sec:model}. When checking a fixed stored universe, initialize the Greedy graph at the masks of every legal initial BST and close it under every request. For a proposed coefficient \(p/q\), give a joint edge with Greedy cost \(g\) and comparator cost \(c\) weight \(w=qg-pc\). Starting with zero, compute an integer potential satisfying
\[
                  F(u)\ \ge\ w(u,v)+F(v)\qquad\text{on every edge }u\to v.
\]
At \(u\) the relaxation takes the maximum of zero and \(w(u,v)+F(v)\) over outgoing edges. A sweep without an increase certifies every inequality. Summing along an execution bounds its total scaled excess by \(\max F-\min F\), which vanishes after division by the number of periods in the limit. The nine- and ten-key verifiers identify states under reflection. At nine keys the maximum potential is 29 for \(p/q=7/4\). At ten it is 41 for \(p/q=9/5\), with 518,859 Greedy states before reflection and 16,796 comparator BSTs.

\paragraph{Bounding the number of stored columns at fixed requested size.}
Consider the tail of a periodic execution with recurring requests \(a_1<\cdots<a_k\). Eventually every recurrently touched column is higher than every column touched only finitely often. We may then delete the latter columns, since even the starting threshold of a scan exceeds their heights. An inactive column outside \([a_1,a_k]\) cannot recur. After a request touches it, the requested key is a tied blocker. A later request on that side can touch the column again only from strictly closer, and there are only finitely many possible requests.

Fix the gap \((a_i,a_{i+1})\), and list the recurring request keys strictly to its right as \(x_1,x_2,\ldots\) in order of increasing distance. We claim that at any time after the transient, for every \(p\ge0\), the \(p+1\) rightmost recurrent columns in the gap cannot all have their viewer sets contained in \(\{x_1,\ldots,x_p\}\). For \(p=0\), a recurrent column must already have a viewer, since its viewer set stays fixed until its next touch.

Suppose the claim fails for \(p\ge1\). Each of the \(p+1\) columns has a nonempty prefix of \(x_1,\ldots,x_p\) as its viewer set. All are visible from \(x_1\), so their heights strictly increase from right to left. Their viewer prefixes are nested in the same order. If two adjacent columns have equal prefixes, they must next be touched on the same row. If a third column of the chosen suffix lies immediately farther left, its old height strictly exceeds the heights of the pair and can only increase before that row. Thus the same scan from the right touches the third column as well. The middle of the three is then permanently shielded by the tied outer columns, contradicting recurrence. Only the farthest two columns can therefore have the same prefix. With \(p+1\) nonempty prefixes of \(p\) possible sizes, their sizes in right-to-left order must be \(1,2,\ldots,p,p\).

Consider the first subsequent request from \(\{x_1,\ldots,x_p\}\). Until then all these viewer sets are unchanged. A request at \(x_j\) with \(j<p\) would touch at least three of the columns on one row, permanently shielding an interior one. Hence this request is at \(x_p\), and it touches exactly the two farthest columns of the suffix. Keep the nearer of the pair. Its farther partner is now a tied blocker on its left, and \(x_p\) itself is a tied blocker on its right. Its viewers are therefore contained in \(\{x_1,\ldots,x_{p-1}\}\). The \(p-1\) nearer columns were untouched and already had all their viewers there. These are now \(p\) rightmost recurrent columns satisfying the forbidden condition for \(p-1\). This proves the induction, including the case \(p=1\).

Immediately after a request at \(a_i\), that key blocks every left-hand viewer of every column in the gap. Applying the claim with \(p=k-i\) gives at most \(k-i\) recurrent gap columns. Immediately after a request at \(a_{i+1}\), reflection gives at most \(i\). Thus every gap vector to be checked satisfies
\[
           0\le d_i\le\min(i,k-i),\qquad
           k+\sum_{i=1}^{k-1}d_i\le k+\lfloor k^2/4\rfloor .
\]
In particular, seven recurring request keys require at most 19 recurrent columns. The free comparator runs on the \(k\) active keys by the projection and embedding in Section~\ref{sec:model}.

\paragraph{Checking all gap vectors.}
For each admissible gap vector, choose the nonempty set of maximum-height columns in an interval. A request at a maximum sees only itself there. Any other request sees the nearest maximum on each available side. Its remaining visible columns lie in its subinterval between maxima. Recursion enumerates the masks of every weak height order. A column with no viewer can never be touched, so the verifier discards that branch when checking full recurrent support.

A periodic trajectory on the retained columns lies in a strongly connected component whose internal edges request all \(k\) keys and together touch every retained column. Take the product of each such component with the comparator trees, retaining all its internal edges. If a smaller gap vector with the same nonempty gaps has no such component, discard the larger vector too. To justify this step, partition each larger gap into the smaller number of nonempty intervals. As in the proof of Lewenstein's inactive-gap lemma \cite[Lemma~6.1]{ML}, a scan hits a part exactly when its maximum height exceeds the incoming threshold. The larger of the two values is the outgoing threshold. A hit sets the part's maximum to the current row time. Thus a recurrent execution touching every column of the larger vector would induce one touching every part of the smaller vector. Smaller request supports are checked at their own values of \(k\).

The counts below sum over the gap vectors tested after pruning and reflection. The last column is the maximum number of relaxation sweeps for a single retained component.
\begin{center}
\small
\begin{tabular}{@{}rcrrr@{}}
\toprule
\(k\)&Coefficient&Gap vectors&Joint states&Max.\ sweeps\\
\midrule
2 & \(4/3\) & 2 & \(10\) & 2 \\
3 & \(8/5\) & 3 & \(165\) & 4 \\
4 & \(7/4\) & 9 & \(5{,}824\) & 7 \\
5 & \(9/5\) & 21 & \(226{,}170\) & 10 \\
6 & \(24/13\) & 70 & \(13{,}298{,}340\) & 17 \\
7 & \(19/10\) & 216 & \(821{,}779{,}101\) & 24 \\
\bottomrule
\end{tabular}
\end{center}
The inequalities cover every offline execution on the recurring suffix, even one whose tree does not return after a period. For \(k=7\) the 57-to-30 witness of Section~\ref{sec:small} matches the computed upper bound, giving \(\rho_{\rm req}(7)=19/10\).

\paragraph{Matching words.}
Number the stored keys from one. Three witnesses need no preparation. For \(W=(1,3)\) on three stored keys, start with root \(2\). Greedy touches two keys per request and a fixed comparator costs 3 per period, giving \(4/3\) on two requested keys.

On four stored keys use \(W=(2,1,4)\) with root \(1\) and right child \(3\), whose children are \(2\) and \(4\). From the first period the Greedy rows cost \(3,1,3\) against 5 per period for a fixed comparator. On seven stored keys use \(W=(5,1,7,5,3,7)\) with the perfectly balanced tree rooted at \(4\) with children \(2,6\). Greedy touches three keys on every request from the outset, giving 18 per period against 11 for a fixed comparator.

For the other words store \(1,\ldots,\max W\). First insert the keys absent from \(W\) in increasing order, then the distinct keys of \(W\) in increasing order. The absent keys form a right spine and every requested key is a leaf. Call this the \emph{spacer-spine tree} of \(W\).

On five stored keys, prepare with \(P=(1)\) and repeat \(W=(3,5,1)\). From the first period the Greedy rows cost \(3,2,3\) against 5 per period for a fixed comparator. This gives \(8/5\) on three requested keys, also sharp for six stored keys. On eight stored keys, prepare with \(P=(3)\) and repeat \(W=(8,6,1,3)\). The row costs are \(4,3,4,3\) from the first period, against 8 per period for a fixed comparator, giving \(14/8\) on four requested keys. For nine stored keys attach \(9\) as the right child of \(8\). Key \(8\) shields \(9\) on every scan, preserving the costs. Proposition~\ref{prop:bitlayout} also gives the four-requested-key bound at the bottom cut \((1,3,2,0)\) in local ranks.

With five requested keys, \(W=(1,5,10,8,3)\) needs no preparation. The per-period costs are 18 and 10, giving \(18/10\) and attaining the ten-stored-key bound.
With six requested keys, prepare with \(P=(3,8)\) and repeat \(W=(13,11,6,1,3,8)\). Greedy and the returning comparator pay 24 and 13 per period, including the first.
For the seven-requested-key word of Section~\ref{sec:small}, preparation \(P=(3,10)\) gives costs 57 and 30 for Greedy and the returning comparator from the first period.
Every preparation requests only keys in its period. On three, five, eight, ten, and thirteen stored keys the words use the layouts of Proposition~\ref{prop:bitlayout} on \(k=2,\ldots,6\) ranks with the maximum number of doubled gaps, at various cuts. The supplement replays the Greedy rows from each start and checks that both the weak height order and the comparator return at period boundaries.

\medskip
\pdfbookmark[1]{References}{paperReferences}

\pdfbookmark[1]{Use of artificial intelligence}{paperAIdisclosure}
\section*{Use of artificial intelligence}
ChatGPT and Claude were used during parts of the thought process stage and during the writing process as well. 
The author takes responsibility for the proofs and computational claims.
\end{document}